\documentclass[superscriptaddress,amsmath,amssymb,aps,longbibliography,twocolumn,showpacs,a4paper]{revtex4-2}
\usepackage{graphicx}
\usepackage{mathtools}
\usepackage{bm}
\usepackage{braket}
\usepackage{xcolor}
\usepackage[utf8]{inputenc}
\usepackage{booktabs}
\usepackage{siunitx}
\usepackage[margin=1in]{geometry}
\usepackage[version=4]{mhchem}
\usepackage{multirow}
\usepackage{comment}
\usepackage[colorlinks=true,linkcolor=blue,citecolor=blue,urlcolor=blue]{hyperref}
\newif\ifshowfigures
\showfiguresfalse
\usepackage[normalem]{ulem} 

\newcommand{\CCSO}{\ce{CsCr2S2O}}

\makeatletter

\renewcommand{\section}{\@startsection{section}{1}{\z@}
  {-2.5ex \@plus -1ex \@minus -.2ex}
  {1.0ex \@plus .2ex}
  {\normalfont\large\bfseries\raggedright}}

\renewcommand{\subsection}{\@startsection{subsection}{2}{\z@}
  {-2.25ex\@plus -1ex \@minus -.2ex}
  {0.8ex \@plus .2ex}
  {\normalfont\normalsize\bfseries\raggedright}}

\def\@seccntformat#1{\csname the#1\endcsname\hskip 0.5em}
\makeatother
\date{\today}

\begin{document}

\title{Large chiral magnon splitting and exchange-driven
thermal spin transport in the insulating altermagnet CsCr$_2$S$_2$O}

\author{Nafise Rezaei}
\affiliation{Skolkovo Institute of Science and Technology, 121205, Bolshoy Boulevard 30, bld. 1, Moscow, Russia.}
\author{Alireza Qaiumzadeh}
\affiliation{Center for Quantum Spintronics, Department of Physics, Norwegian University of Science and Technology, NO-7491 Trondheim, Norway}
\affiliation{State Key Laboratory of Advanced Technology for Materials Synthesis and Processing, Wuhan University of Technology, Wuhan, China}
\author{Artem R. Oganov}
\affiliation{Skolkovo Institute of Science and Technology, 121205, Bolshoy Boulevard 30, bld. 1, Moscow, Russia.}
\author{Mojtaba Alaei}
\affiliation{Skolkovo Institute of Science and Technology, 121205, Bolshoy Boulevard 30, bld. 1, Moscow, Russia.}

\begin{abstract}
We predict a large chiral magnon splitting and zero-field
exchange-driven thermal magnon spin transport in the insulating orthorhombic
phase of the d-wave altermagnet CsCr$_2$S$_2$O.
Using DFT$+U$, linear spin-wave theory and Boltzmann
transport calculations, we trace both effects to
ligand geometry.
Linear Cr--O--Cr bridges mediate antiferromagnetic
exchange, whereas bent Cr--S--Cr bridges mediate
ferromagnetic exchange of nearly equal magnitude.
This contrast splits magnons of opposite chirality
without spin--orbit coupling.
The chiral magnon splitting reaches about $30$~meV, roughly
ten times that measured in MnTe and hematite.
The exchange-driven magnon spin current is purely
transverse (dissipative spin Nernst effect) for
temperature gradients along either in-plane
crystal axis and purely longitudinal (spin
Seebeck effect) for gradients along their bisectors.
At $100$~K, the maximum longitudinal coefficient
is $1.8$~meV/K per layer for an assumed magnon
lifetime of $10$~ps.
Acoustic magnons contribute $99\%$ of the net
response, and momenta with local splittings below
$10$~meV contribute $72\%$.
Increasing $U$ reduces the peak splitting but
enhances spin transport through magnon softening
at fixed lifetime.
\end{abstract}


\maketitle

\section{Introduction}

Magnetic order can be classified according to
whether symmetry permits a finite net spin
magnetization or constrains it to vanish.
Within the spin space group framework, these
two possibilities define ferromagnetic and
antiferromagnetic orders, respectively, in the
absence of spin--orbit coupling~\cite{Liu2026Classification}.
Symmetry-enforced magnetic compensation,
however, does not necessarily imply spin
degeneracy at every crystal momentum.
Altermagnets constitute the collinear subclass
of antiferromagnets exhibiting momentum-dependent
spin splitting without spin--orbit
coupling~\cite{
Sandratskii1981MnTe,noda2016momentum,okugawa2018weakly,Hayami2019,PhysRevB.99.184432,naka2019spin, Yuan2020, PhysRevB.102.144441, Smejkal2022Symmetry,Smejkal2022Landscape,
Liu2026Classification}.
In these systems, opposite-spin sublattices
are related by crystal rotations or mirror
reflections, possibly combined with fractional
translations, but are not connected by pure
translation or inversion.
The resulting spin splitting alternates in
sign across momentum space, as observed in
the electronic bands of MnTe,
CrSb~\cite{Krempasky2024,Lee2024MnTeARPES,Osumi2024MnTeARPES,Reimers2024,Yang2025CrSbARPES,Ding2024CrSbARPES},
and CoNb$_4$Se$_8$~\cite{DeVita2026CoNb4Se8}.
The same symmetry principles also allow
exchange interactions to lift the degeneracy
of magnons with opposite
chiralities~\cite{Smejkal2023ChiralMagnons}.

Magnons can transport angular momentum through an insulating magnet
without a charge current~\cite{Kajiwara2010,Chumak2015}. In a
compensated magnet, the generation of a  magnon spin current by a temperature
gradient depends on the symmetry of the magnon dispersion.
In MnTe and hematite, weak long-range exchange gives rise to measured
splittings of $2$--$3$~meV~\cite{Liu2024MnTeMagnons,
Sun2025Hematite,Alaei2025MnTe}. Even for a larger splitting,
the ideal $g$-wave symmetry of these materials would forbid the
nonrelativistic linear magnon spin-splitter
response~\cite{Hoyer2025Hematite}.
In $d$-wave altermagnets, exchange-induced magnon
splitting can generate longitudinal and transverse
magnon spin currents to first order in the temperature
gradient, even in the absence of spin--orbit coupling
and external magnetic fields~\cite{Cui2023Magnon,
Weissenhofer2024}. Experimental evidence for a transverse magnon
spin current arising from altermagnetic magnon
spin splitting has recently been reported in
LuFeO$_3$ films~\cite{Yang2026LuFeO3}.
Altermagnetism also influences the intrinsic magnon
thermal Hall and spin Nernst responses through the
interplay between magnon band splitting and Berry
curvature~\cite{Syljuasen2025Quantum}.
Understanding how microscopic exchange interactions
govern both the magnon spectrum and thermally driven
spin transport is therefore essential for identifying
efficient insulating altermagnets.

\begin{figure*}[htb!]
  \centering
  \includegraphics[width=\textwidth]{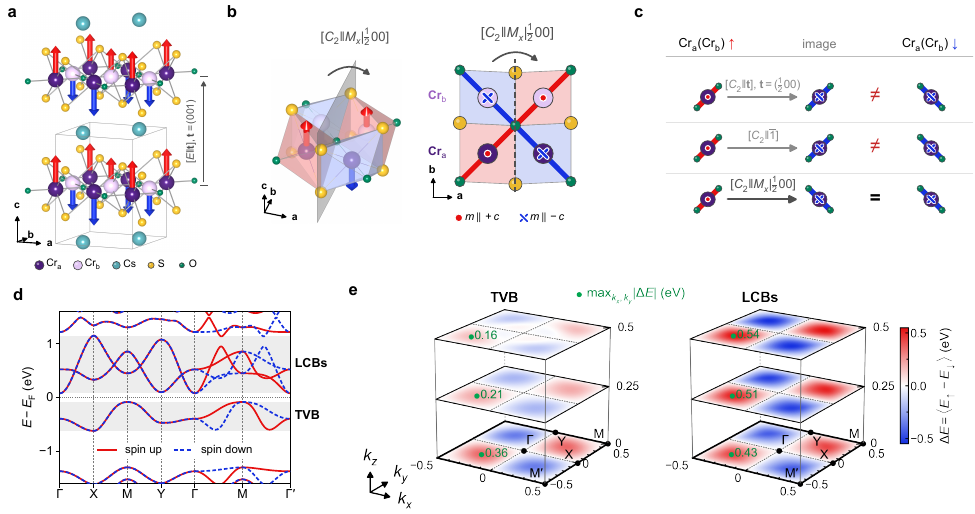}
 \caption{\textbf{Structure, spin symmetry and electronic spin splitting of orthorhombic CsCr$_2$S$_2$O} (DFT$+U$, $U=2.5$~eV, no SOC).
\textbf{a},~C-type order; arrow lengths scale with the Cr$_a$/Cr$_b$ moments.
\textbf{b},~The spin-exchanging mirror $[C_2\Vert M_x|\tfrac12 00]$ in three dimensions and in the $ab$ projection.
\textbf{c},~Operations tested for mapping opposite-spin Cr sites.
\textbf{d},~Spin-resolved bands.
\textbf{e},~Spin splitting of the top valence band (TVB) and the lowest conduction bands (LCBs) at three $k_z$; green points mark the maxima (eV).}
  \label{fig:symmetry}
\end{figure*}
The magnon splitting is governed by the exchange contrast between symmetry-related magnetic sublattices. Large splittings are therefore expected when equidistant magnetic ions are connected through different ligands by short-range exchanges of opposite signs, so that their difference becomes comparable to their individual magnitudes. Such a sign contrast has been predicted for Cr$_2$Se$_2$O monolayers~\cite{Cui2023Magnon}, a geometry common to inverse-Lieb materials~\cite{Chang2026InverseLieb}; these monolayers, however, have not yet been experimentally realized. In the bulk insulator La$_2$O$_3$Mn$_2$Se$_2$, the O- and Se-mediated second-neighbour exchanges are both antiferromagnetic, resulting in a relatively small exchange contrast at ambient pressure. Its calculated spin Seebeck response increases approximately fourfold under a pressure of
$40$~GPa~\cite{Rezaei2026La2O3Mn2Se2}. Large chiral magnon splittings have also been
predicted for CrSb~\cite{Beida2025CrSbMagnons}
and for the C-type magnetic configuration of
KV$_2$Se$_2$O~\cite{Santos2026KV2Se2OMagnons}.
In CrSb, recent inelastic neutron scattering
experiments have resolved coherent, chirally
split magnon branches~\cite{Singh2026CrSb}.
Both compounds, however, are metallic, leaving
open the question of whether comparably large
magnon splittings can be realized in bulk
insulating altermagnets.

\CCSO\ is a synthesized layered altermagnet in which each Cr ion is connected to its diagonal Cr neighbours through both O and S. Neutron powder diffraction shows C-type order below $T_{\mathrm N}=326$~K. On further cooling, a metal--insulator transition at $T_{\mathrm{MI}}=305$~K transforms the metallic tetragonal ($P4/mmm$) phase into an insulating orthorhombic ($Pmam$) phase, in which the Cr sites split into two types while the C-type order is preserved~\cite{Liu2026}. Theoretical studies have linked the transition to a bond order coupled to a spin-density wave~\cite{Xu2026SDWBO} and to correlation-amplified distortions of the S ligands~\cite{Chen2026Ligand}. The consequences of mixed oxygen and sulfur
coordination for the magnon spectrum remain unclear.
The Goodenough--Kanamori rules have been used to
assign antiferromagnetic exchange to both the
Cr--O--Cr and Cr--S--Cr paths~\cite{Liu2026}.

Here we show that the two diagonal exchange
pathways in the insulating orthorhombic phase
of \CCSO\ have opposite signs and nearly equal
magnitudes.
Mapping DFT$+U$ total energies onto an effective
spin Hamiltonian yields antiferromagnetic exchange
through O and ferromagnetic exchange through S,
with both signs independently reproduced by
TB2J calculations.
A Wannier-function analysis suggests a microscopic
origin for this contrast.
The nearly linear Cr--O--Cr bridge favours hopping
between occupied Cr $d$ orbitals, whereas the bent
Cr--S--Cr bridge enhances hopping between occupied
and unoccupied orbitals, favouring ferromagnetic
exchange through Hund's coupling.
\CCSO\ thus realizes this opposite-sign exchange mechanism in a bulk insulator at ambient pressure. The resulting exchange contrast produces a splitting of opposite-chirality magnons of about $30$~meV ($24$--$38$~meV along $\Gamma$--M across different model variants), as obtained from linear spin-wave theory. This splitting is approximately an order of magnitude larger than those reported for MnTe and hematite, consistent with the substantially smaller calculated exchange contrasts in these materials.
The calculated magnon spin-current response is
comparable to that predicted for insulating
altermagnetic monolayers under the same transport
assumptions. The response is longitudinal for
temperature gradients bisecting the in-plane
crystal axes and transverse for gradients along
either axis. A momentum-resolved analysis further
reveals that the dominant contribution originates
from acoustic magnons with relatively small local
splittings, demonstrating that the maximum magnon
splitting alone is insufficient to predict the
efficiency of thermal spin transport.

\section{Results}

\subsection{Structure and altermagnetic order}

Figure~\ref{fig:symmetry}a shows the experimentally refined low-temperature (LT) structure used in our calculations ($180$~K; space group $Pmam$, No.~51; $a=5.6049$, $b=5.6285$, $c=7.4054$~\AA)~\cite{Liu2026}. Cr$_2$S$_2$O layers alternate with Cs sheets along $c$, and each Cr occupies a mixed-ligand octahedron of two O and four S atoms. The structure is centrosymmetric, but cooperative displacements of Cs, S and O create two inequivalent Cr sites, Cr$_a$ (dark) and Cr$_b$ (light), which form separate chains along $a$ (Fig.~\ref{fig:symmetry}b). They differ mainly in their Cr--S bonds ($2.615$ and $2.462$~\AA), whereas the Cr--O bonds ($1.990$ and $1.982$~\AA) and the Cr network change little. Bond-valence sums of $+2.22$ (Cr$_a$) and $+2.81$ (Cr$_b$) indicate partial Cr$^{2+}$/Cr$^{3+}$ charge disproportionation~\cite{Liu2026}.

This cell is a $\sqrt{2}\times\sqrt{2}\times1$ reconstruction, with axes rotated by $45^\circ$, of the high-temperature (HT) tetragonal parent phase ($P4/mmm$; $a=3.9733$, $c=7.4429$~\AA), which has a single Cr site and corresponds to the modulation $\mathbf q=(1/2,1/2,0)$ in tetragonal coordinates~\cite{Liu2026}. The transition occurs at $T_{\mathrm{MI}}=305$~K, inside the C-type state that orders at $T_{\mathrm N}=326$~K; it turns a metal into an insulator with an activation energy of $0.196$~eV inferred
from resistivity measurements and splits the Cr site while preserving the magnetic order~\cite{Liu2026}.

In the C-type order (arrows in Fig.~\ref{fig:symmetry}a), nearest-neighbour moments within a layer are antiparallel and point along $c$, and adjacent layers are related by the spin-preserving translation $[E\Vert\mathbf t]$, $\mathbf t=(001)$~\cite{Liu2026}. Each Cr type carries up and down moments in equal numbers, so compensation holds within each type. At $U=2.5$~eV, DFT+$U$ gives magnetic moments of
$3.48~\mu_{\mathrm B}$ on Cr$_a$ and
$2.89~\mu_{\mathrm B}$ on Cr$_b$.
The calculated interlayer exchange and magnetic
anisotropy favour C-type stacking with moments
along $c$.

The local environments of opposite-spin Cr sites
of the same crystallographic type are related by
a change in orientation, with their Cr--O--Cr
chains running along different in-plane diagonals, red and blue lines in Fig.~\ref{fig:symmetry}b,c. Neither the half-translation $[C_2\Vert\mathbf t]$, $\mathbf t=(\tfrac12 00)$, nor inversion $[C_2\Vert\bar 1]$ maps one spin environment onto the other; the mirror operations $[C_2\Vert M_x|\tfrac12 00]$ and $[C_2\Vert M_y|\tfrac12 00]$ do (Fig.~\ref{fig:symmetry}b,c)~\cite{Liu2026,Smejkal2022Symmetry}. \CCSO\ is therefore an altermagnet whose spin splitting vanishes on the planes $k_x=0,\pi/a$ and $k_y=0,\pi/b$ and is allowed elsewhere.

The electronic bands display the resulting $d_{xy}$ texture. Without spin--orbit coupling, $\Delta E_n=E_{\uparrow,n}-E_{\downarrow,n}$ obeys
\[
\begin{aligned}
\Delta E_n(-k_x,k_y,k_z)
&=\Delta E_n(k_x,-k_y,k_z)\\
&=-\Delta E_n(\mathbf k).
\end{aligned}
\]
The bands are thus spin degenerate along $\Gamma$--X--M--Y--$\Gamma$ but split along the diagonal $\Gamma$--M--$\Gamma'$ (Fig.~\ref{fig:symmetry}d), and $\Delta E$ changes sign between neighbouring quadrants of the $k_xk_y$ plane (Fig.~\ref{fig:symmetry}e). The largest splittings are $0.36$~eV for the top valence band at $k_z=0$ and $0.54$~eV for the two lowest conduction bands at $k_z=\pi/c$. The magnon splitting, however, is set by the magnetic interactions, to which we now turn.

\subsection{Effective spin Hamiltonian}

\begin{figure}[t]
  \centering
  \includegraphics[width=\columnwidth]{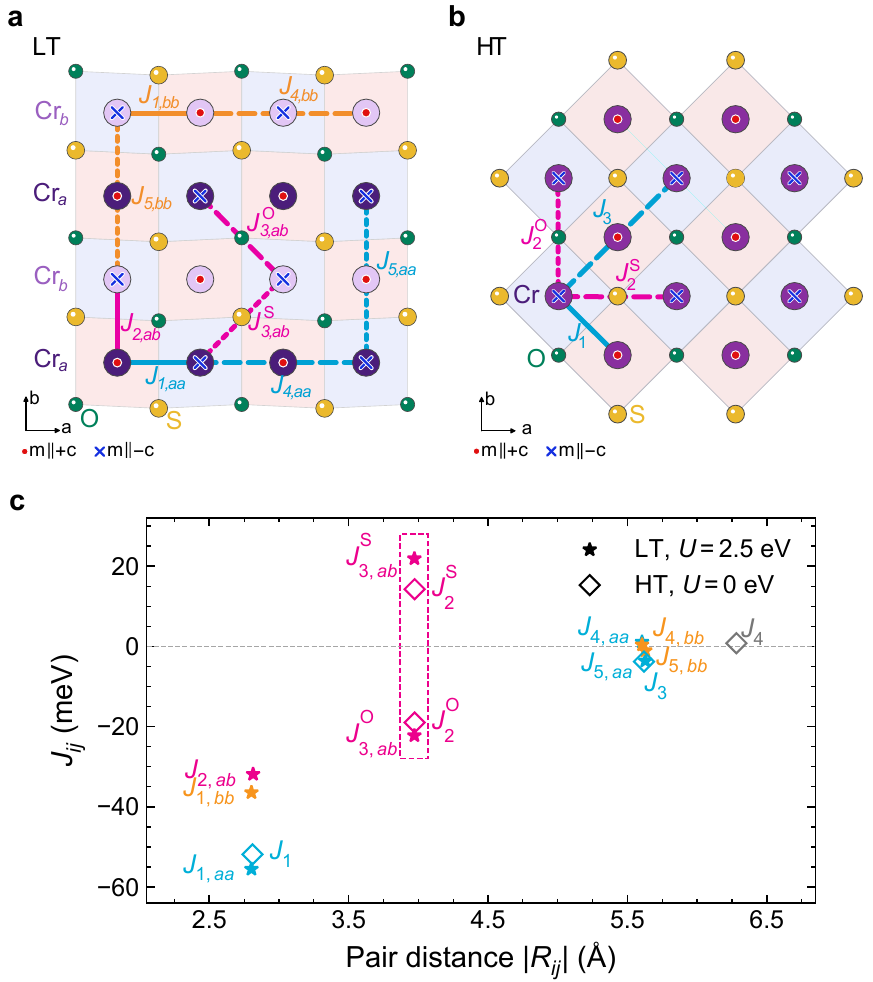}
  \caption{\textbf{Exchange interactions of CsCr$_2$S$_2$O.}
  \textbf{a},\textbf{b},~Exchange paths in the LT (\textbf{a}) and HT (\textbf{b}) phases; superscripts O and S denote the bridging ligand.
  \textbf{c},~Unit-spin exchange energies versus Cr--Cr distance for LT ($U=2.5$~eV) and HT ($U=0$); negative values are antiferromagnetic. Full parameters are given in Supplementary Table~S1.}
  \label{fig:exchange}
\end{figure}
We describe the spin excitations of the insulating state with
\begin{equation}
\mathcal H=-\sum_{\langle ij\rangle}J_{ij}\,\hat{\mathbf s}_i\cdot\hat{\mathbf s}_j
+D\sum_i(S_i^z)^2,
\label{eq:spin-hamiltonian}
\end{equation}
where $\hat{\mathbf s}_i=\mathbf S_i/S_i$ is a unit vector along the spin of length $S_a=2$ or $S_b=3/2$ (high-spin $d^4$ and $d^3$), each bond is counted once, $z\parallel c$ and $J<0$ is antiferromagnetic. The $J_{ij}$ are fitted to DFT$+U$ energies of collinear configurations (Methods) and plotted in Fig.~\ref{fig:exchange}c. We calculate the exchanges at $U=2.5$, $3.5$ and $4.5$~eV for the LT phase and at $U=0$, $2.5$, $3.5$ and $4.5$~eV for the HT phase (Supplementary Table~S1); unless stated otherwise, we use $U=2.5$~eV for LT, as in Ref.~\cite{Liu2026}, and $U=0$ for HT. For the LT structure, $U=2.5$~eV gives a
calculated charge gap comparable in magnitude
to the activation energy inferred from
resistivity measurements.

The nearest-neighbour couplings $J_{1,aa}=-55.51$, $J_{1,bb}=-36.43$ and $J_{2,ab}=-31.86$~meV stabilize the in-plane C-type order (Fig.~\ref{fig:exchange}a). A weak ferromagnetic interlayer coupling ($J_{\perp}=+0.58$ and $+0.33$~meV for Cr$_a$ and Cr$_b$) and $D=-0.0632$~meV fix the parallel stacking and the easy axis along $c$. Classical Monte Carlo simulations of the spin
Hamiltonian for the fixed LT structure yield
C-type order and a heat-capacity maximum near
$270$~K (Supplementary Table~S1).

The key feature is the pair of diagonal exchanges. At the same distance ($3.97$~\AA), the O-mediated coupling is antiferromagnetic, $J_{3,ab}^{\mathrm O}=-22.24$~meV, whereas the S-mediated one is ferromagnetic, $J_{3,ab}^{\mathrm S}=+21.87$~meV (dashed box in Fig.~\ref{fig:exchange}c). This follows from the bridge geometry: the linear Cr--O--Cr bond ($180^\circ$) favours antiferromagnetic superexchange, whereas the bent Cr--S--Cr bonds ($103^\circ$) open ferromagnetic channels~\cite{Ushakov2013ChromiumSulfides}. Effective Cr--Cr hoppings through each bridge make this explicit: hopping between occupied orbitals is about twice as large through O as through S, whereas hopping from occupied into empty orbitals is about twelve times larger through S (Supplementary Note~4). TB2J gives the same signs ($-22.19$ and $+16.50$~meV; Supplementary Note~2)~\cite{He2021TB2J}. A similar O/S contrast appears in the tetragonal phase, where the same diagonals are $J_2^{\mathrm O}=-18.98$ and $J_2^{\mathrm S}=+14.26$~meV ($U=0$; Fig.~\ref{fig:exchange}b,c); it is also present, though not discussed, in the exchange parameters of Xu et al.\ at $U=2$ and $4$~eV~\cite{Xu2026SDWBO}. For the metallic HT phase, we use $U=0$.
At the three sampled values of $U=2.5$, $3.5$
and $4.5$~eV, DFT favours a competing
$2a\times2a$ magnetic state over C-type order.
In this state, all Cr--O--Cr bonds are
antiparallel and all Cr--S--Cr bonds are parallel,
at the cost of frustrating half of the $J_1$
bonds (Supplementary Note~3).
At $U=2$~eV, C-type order lies only
$1.3$~meV/Cr below this competing state.

\subsection{Magnon splitting}
\begin{figure}[t]
  \centering
  \includegraphics[width=\columnwidth]{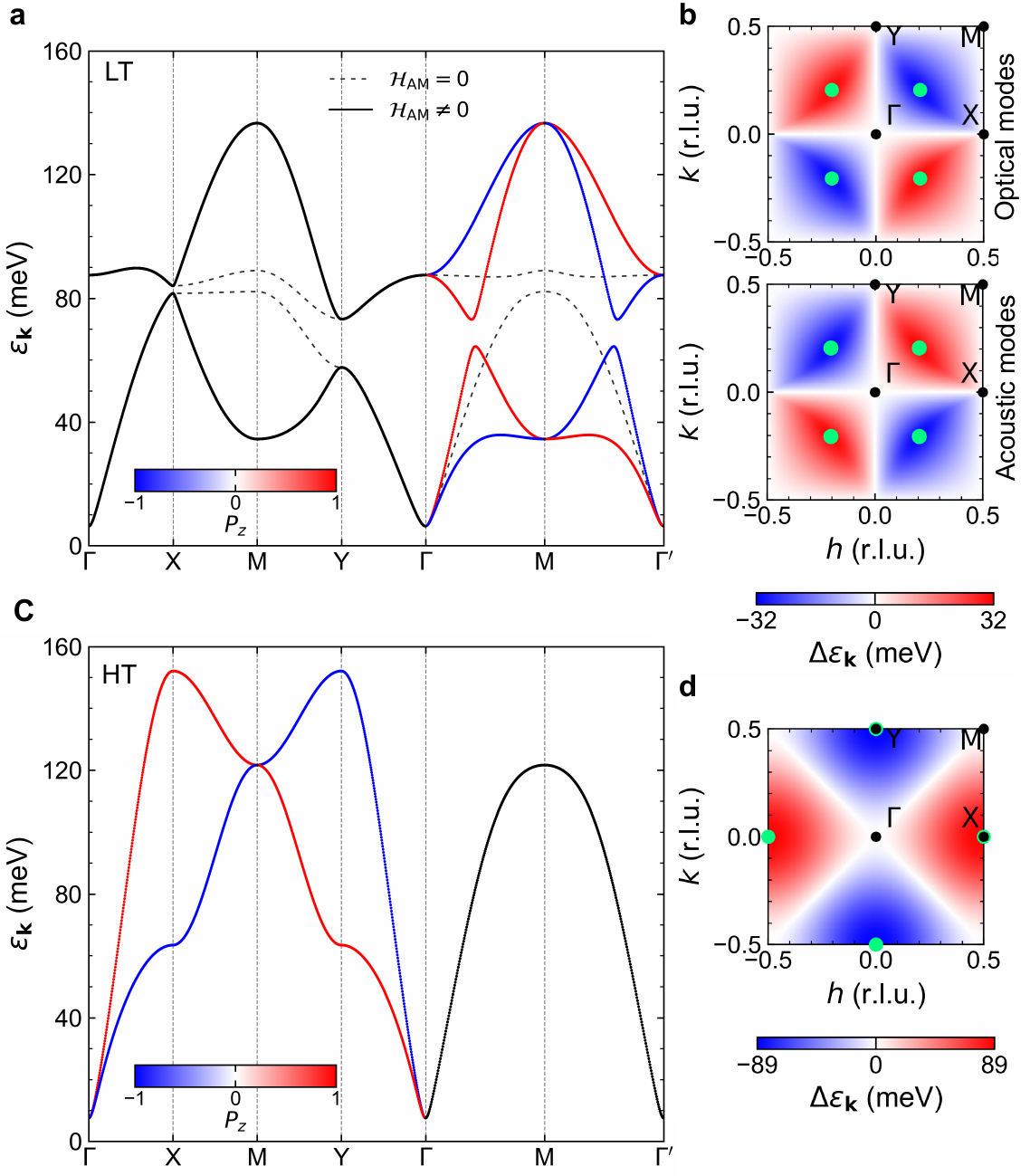}
\caption{\textbf{Magnon bands and spin splitting of CsCr$_2$S$_2$O.}
\textbf{a},~Magnon dispersion of the orthorhombic LT phase ($U=2.5$~eV) with (solid) and without (dashed) the O/S exchange contrast $\mathcal H_{\mathrm{AM}}$ (Eq.~\eqref{eq:reference-hamiltonian}); colours give $P_z$.
\textbf{b},~Splitting of the LT optical and acoustic pairs in the $(h,k,0)$ plane.
\textbf{c},\textbf{d},~Magnon dispersion and splitting of the tetragonal HT phase ($U=0$). Green points mark the maxima. The in-plane momenta $h=k_xa/(2\pi)$ and
$k=k_yb/(2\pi)$ are expressed in reciprocal
lattice units (r.l.u.) of the orthorhombic LT cell in
panel~b and the tetragonal HT cell in panel~d,
with $a$ and $b$ denoting the respective
in-plane lattice constants.}
\label{fig:magnons}
\end{figure}

We calculate the magnon spectra from the spin Hamiltonian of Eq.~\eqref{eq:spin-hamiltonian} with linear spin-wave theory~\cite{Toth2015SpinW}, about the collinear C-type ground state with moments along $c$. The spin lengths are $S_a=2$ and $S_b=3/2$ in the LT phase and $S=3/2$ in the HT phase. The LT spectrum (Fig.~\ref{fig:magnons}a) has four branches, two of each chirality, with doublets at $6.34$ and $87.53$~meV at $\Gamma$ and a maximum energy of $136.6$~meV in the
$k_z=0$ plane. Opposite-spin modes are degenerate along $\Gamma$--X--M--Y--$\Gamma$ and split along $\Gamma$--M--$\Gamma'$. We identify the chirality by the circular polarization
\begin{equation}
P_z(\mathbf k,\varepsilon)=
\frac{\operatorname{Im}[S^{xy}(\mathbf k,\varepsilon)-S^{yx}(\mathbf k,\varepsilon)]}
{\operatorname{Re}[S^{xx}(\mathbf k,\varepsilon)+S^{yy}(\mathbf k,\varepsilon)]},
\label{eq:magnon-polarization}
\end{equation}
where $S^{\alpha\beta}$ is the dynamical
spin-correlation tensor.
For an isolated circularly polarized mode with
finite spectral weight, $P_z=\pm1$ distinguishes
the two senses of precession
(Fig.~\ref{fig:magnons}a).
At a degeneracy, Eq.~\eqref{eq:magnon-polarization}
evaluated for the combined spectral weight can
yield a reduced or vanishing polarization even
when the two modes carry opposite spins.
For $\mathbf Q\parallel c$, the numerator of Eq.~\eqref{eq:magnon-polarization} is proportional to the neutron chiral factor used for hematite~\cite{Sun2025Hematite}.

We define the splitting of the acoustic ($n=1$)
and optical ($n=2$) pairs as
$\Delta\varepsilon_n=
\varepsilon_{+,n}-\varepsilon_{-,n}$,
where the signs label the two conserved spin
sectors defined in Methods.
The splitting has $d_{xy}$ symmetry.
It vanishes on the axes and zone boundaries,
changes sign under $h\rightarrow-h$ or
$k\rightarrow-k$, and reaches $31.2$~meV
near $|h|=|k|=0.205$ in the $(h,k,0)$ plane, see Fig.~\ref{fig:magnons}b, in reciprocal-lattice
units (r.l.u.) of the LT cell. The acoustic and optical pairs have equal and opposite splittings, $\Delta\varepsilon_2=-\Delta\varepsilon_1$.
This relation follows from the equal traces
of the two normal blocks of the spin-wave
Hamiltonian, as demonstrated in
Supplementary Note~6, Eq.~(S10).
The analytical dispersion of all four magnon
branches is given by Eq.~(S19) therein.

The splitting originates from the diagonal exchanges. The O- and S-mediated diagonals swap orientation between the two spin environments, so magnons of opposite chirality, which precess mainly on opposite sublattices, meet different exchange along a given diagonal. To isolate this effect, we separate the diagonal mean and contrast,
\begin{equation}
\bar J_3=\frac{J_{3,ab}^{\mathrm O}+J_{3,ab}^{\mathrm S}}{2},
\qquad
\Delta=\frac{J_{3,ab}^{\mathrm O}-J_{3,ab}^{\mathrm S}}{2},
\label{eq:exchange-contrast}
\end{equation}
and write
\begin{equation}
\begin{aligned}
\mathcal H=&\mathcal H_{\mathrm{AFM}}+\mathcal H_{\mathrm{AM}},\\
\mathcal H_{\mathrm{AM}}=&-\Delta\left(
\sum_{\langle ij\rangle_{3,ab}^{\mathrm O}}\hat{\mathbf s}_i\cdot\hat{\mathbf s}_j
-\sum_{\langle ij\rangle_{3,ab}^{\mathrm S}}\hat{\mathbf s}_i\cdot\hat{\mathbf s}_j
\right),
\end{aligned}
\label{eq:reference-hamiltonian}
\end{equation}
where $\mathcal H_{\mathrm{AFM}}$ uses $\bar J_3$ for both diagonals and keeps every other term. At $U=2.5$~eV, $\bar J_3=-0.19$ and $\Delta=-22.06$~meV. Setting $\mathcal H_{\mathrm{AM}}=0$ restores a spin-reversing half-translation and makes opposite-spin magnons degenerate, despite the unequal spin lengths and distinct $aa$ and $bb$ couplings; it also lowers the upper edge of the spectrum
in the $k_z=0$ plane from $136.6$ to $89.8$~meV (dashed curves in Fig.~\ref{fig:magnons}a). Within this Hamiltonian, a finite exchange
contrast $\Delta$ is necessary for the
magnon splitting. The same decomposition describes MnTe and hematite, where the direction-dependent exchange is long-ranged: tenth neighbours in MnTe and thirteenth neighbours at $6.5$~\AA\ in hematite. In our unit-spin convention, $|\Delta|$ amounts to $0.18$~meV in MnTe~\cite{Alaei2025MnTe} and $0.63$~meV in hematite~\cite{Sun2025Hematite} from DFT ($0.28$ and $0.69$~meV from fits to neutron data~\cite{Liu2024MnTeMagnons,Sun2025Hematite}). In \CCSO\ it comes from third neighbours and is much larger.

Each Cr has two O-mediated and two S-mediated
diagonal neighbours. Their contributions to the
exchange contrast cancel at $\Gamma$.
In the linear spin-wave Hamiltonian, the exchange
contrast generates a momentum-dependent coupling
between magnons on the Cr$_a$ and Cr$_b$ sites
with parallel spins. This coupling enters the
off-diagonal elements of the two normal blocks
of the spin-wave Hamiltonian with opposite signs,
$\pm u(\mathbf{k})$, where
\begin{equation}
u(\mathbf{k})=
\frac{4\Delta}{\sqrt{S_aS_b}}
\sin\frac{k_xa}{2}
\sin\frac{k_yb}{2},
\end{equation}
see Supplementary Note~6.
The opposite signs reflect the interchange of
the O- and S-mediated exchange paths between
the two spin environments and give rise to
the $d_{xy}$ magnon splitting.
Near $\Gamma$, the leading splitting is
proportional to $k_xk_y$, whereas the uniform
modes are insensitive to $\Delta$ at fixed
$\bar J_3$.
The splitting persists for isotropic exchange
alone. The axial anisotropy $D$ primarily opens
a gap in the acoustic pair.

The $d_{xy}$ pattern persists across all model
variants. Increasing $U$ from $2.5$ to $4.5$~eV
reduces $|\Delta|$ from $22.06$ to $18.25$~meV
and the peak splitting along $\Gamma$--M from
$31.2$ to $26.6$~meV ($29.5$~meV at
$U=3.5$~eV, Supplementary Table~S5 and Fig.~S2).
Setting $S_a=S_b=7/4$ or using the DFT moments
to estimate the spin lengths gives peak
splittings along this path of $29.8$ and
$38.2$~meV, respectively.
Replacing the intralayer exchanges by their
TB2J values while retaining $J_\perp$ and $D$
gives $24.0$~meV.
The reference splitting is roughly an order
of magnitude larger than the measured
splittings in MnTe and
hematite~\cite{Liu2024MnTeMagnons,Sun2025Hematite}.


The tetragonal phase ($U=0$) has one opposite-spin pair (Fig.~\ref{fig:magnons}c). Its splitting has $d_{x^2-y^2}$ symmetry in the HT axes, rotated by $45^\circ$ from the LT axes, and reaches $88.6$~meV at X and Y (Fig.~\ref{fig:magnons}d). Splitting therefore does not require two inequivalent Cr sites. Because the two models differ in $U$ and spin lengths, their magnitudes should not be compared directly.

\subsection{Thermal spin transport}
We consider a single magnetic domain of the
insulating LT phase with the N\'eel vector
along $c$.
A temperature gradient drives a magnon spin
current polarized along $z\parallel c$.
We write the sheet magnon spin current per magnetic
layer as
$j_i^z=-\sum_j\sigma_{ij}\partial_jT$.
At zero magnetic field, we evaluate
the spin-current coefficient
within the relaxation-time approximation,
assuming a common magnon lifetime
$\tau=10$~ps~\cite{Cui2023Magnon,Weissenhofer2024},
\begin{equation}
\begin{aligned}
\sigma_{ij}&=\frac{\tau\hbar}{N_{\mathbf k}A_{\rm cell}}
\sum_{\mathbf k}W_{ij}(\mathbf k),\\
W_{ij}(\mathbf k)&=\sum_{\nu}s_{\nu\mathbf k}\,
v_{\nu i}v_{\nu j}\,
\frac{\partial n_{\rm B}(\varepsilon_{\nu\mathbf k})}{\partial T},
\end{aligned}
\label{eq:spin-transport-coefficient}
\end{equation}
where $W_{ij}(\mathbf k)$ is the
momentum-resolved transport weight,
which can take either sign,
$N_{\mathbf k}$ is the number of sampled
momenta, $A_{\rm cell}=ab$ is the in-plane
unit-cell area,
$v_{\nu i}=\hbar^{-1}
\partial\varepsilon_{\nu\mathbf k}/\partial k_i$
is the magnon group velocity,
$s_{\nu\mathbf k}=\Delta S^z_{\rm tot}=\pm1$
is the dimensionless magnon spin (Methods),
and $n_{\rm B}$ is the equilibrium
Bose--Einstein distribution, with
$\partial n_{\rm B}/\partial T
=\varepsilon\,n_{\rm B}(1+n_{\rm B})/(k_{\rm B}T^2)$.

Under the combined symmetry operations
$[C_2\Vert M_x|\tfrac12 00]$ and
$[C_2\Vert M_y|\tfrac12 00]$,
the triplet $(s_{\nu\mathbf k},v_{\nu x},v_{\nu y})$ transforms into
$(-s_{\nu\mathbf k},-v_{\nu x},v_{\nu y})$ and $(-s_{\nu\mathbf k},v_{\nu x},-v_{\nu y})$,
respectively.
Consequently, the contributions proportional
to $s_{\nu\mathbf k}v_{\nu x}^2$ and $s_{\nu\mathbf k}v_{\nu y}^2$ cancel between
mirror-related states, whereas those proportional
to $s_{\nu\mathbf k}v_{\nu x}v_{\nu y}$ add.
Thus, $\sigma_{xx}=\sigma_{yy}=0$, while
a finite $\sigma_{xy}$ is symmetry allowed.
The equality $\sigma_{xy}=\sigma_{yx}$ follows
from the symmetric velocity product in
Eq.~\eqref{eq:spin-transport-coefficient}.

For a temperature gradient along $a$ or $b$, magnons of opposite spin
flow in opposite transverse directions at equal rates: their transverse
number and heat currents cancel, whereas their spin currents add.
The transverse response is therefore a pure spin current.
This spin current is purely exchange-driven: it arises from the
anisotropic group velocities of opposite-spin magnons~\cite{Cui2023Magnon}
and requires neither spin--orbit coupling nor an external magnetic field.
The symmetric off-diagonal response, $\sigma_{xy}=\sigma_{yx}$,
distinguishes this mechanism from the intrinsic Hall-type spin Nernst
effect associated with magnon Berry
curvature~\cite{Cheng2016SNE,Zyuzin2016SNE,Syljuasen2025Quantum}.

\begin{figure}[t]
  \centering
  \includegraphics[width=\columnwidth]
  {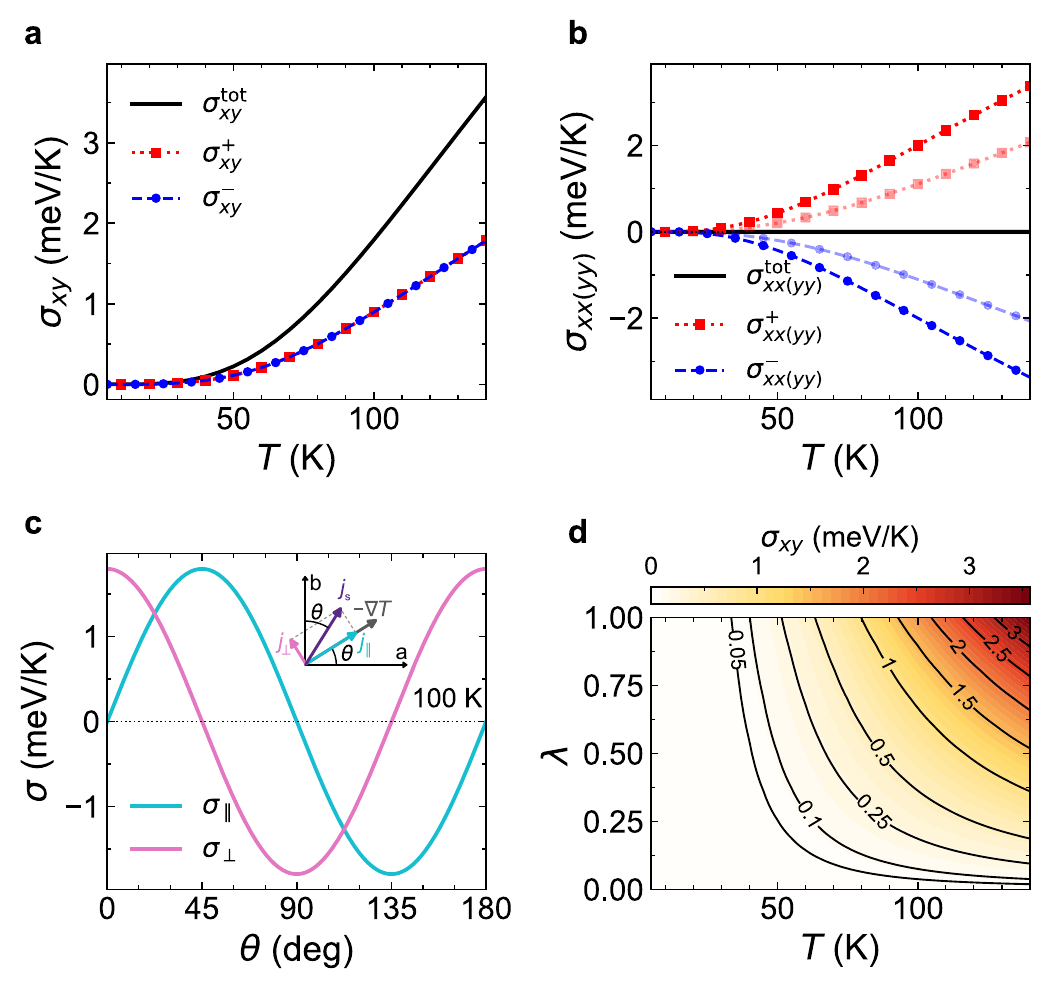}
  \caption{\textbf{Exchange-driven longitudinal magnon spin Seebeck effect and transverse dissipative magnon spin Nernst effect of LT CsCr$_2$S$_2$O}
  ($U=2.5$~eV, $\tau=10$~ps, per magnetic layer).
  \textbf{a},\textbf{b},~Off-diagonal
  ($\sigma_{xy}$) and diagonal
  ($\sigma_{xx}$, dark, and $\sigma_{yy}$,
  light) contributions.
  The $+$ and $-$ labels distinguish the
  two opposite-spin sectors.
  \textbf{c},~Longitudinal and transverse
  spin-current coefficients at $100$~K versus
  the angle $\theta$ of $-\nabla T$ from $a$.
Inset: the spin current
  $\mathbf j_{\rm s}=\mathbf j_\parallel+\mathbf j_\perp$
  makes the same angle $\theta$ with $b$.
  \textbf{d},~$\sigma_{xy}$ versus temperature
  and exchange-contrast scaling parameter
  $\lambda$, with $\lambda=1$ corresponding
  to the fitted model. 
  }
  \label{fig:spintransport}
\end{figure}

We decompose the spin-current coefficient into
contributions from the two magnon spin sectors,
$\sigma_{ij}=\sigma_{ij}^{+}+\sigma_{ij}^{-}$,
where the superscripts $\pm$ denote magnons
carrying spin angular momentum $\pm\hbar$
along the $z$ axis.
Mirror symmetry implies
$\sigma_{xx}^{+}=-\sigma_{xx}^{-}$,
$\sigma_{yy}^{+}=-\sigma_{yy}^{-}$ and
$\sigma_{xy}^{+}=\sigma_{xy}^{-}$.
At $100$~K, the two spin sectors contribute
equally to $|\sigma_{xy}|\simeq1.8$~meV/K,
while their contributions to $\sigma_{xx}$
are approximately $\pm2.0$~meV/K
(Fig.~\ref{fig:spintransport}a,b).

Let $\theta$ denote the angle of the applied in-plane
temperature gradient $-\nabla T$, measured from the $a$ axis;
the longitudinal and transverse directions are defined
with respect to $-\nabla T$.
Defining the longitudinal and transverse unit
vectors as
$\hat{\mathbf e}_\parallel=(\cos\theta,\sin\theta)$
and
$\hat{\mathbf e}_\perp=(-\sin\theta,\cos\theta)$,
respectively, we obtain the corresponding
spin-current coefficients from
$\mathbf j^z\cdot\hat{\mathbf e}_\alpha
=\sigma_\alpha|\nabla T|$,
with $\alpha=\parallel,\perp$;
\begin{equation}
\sigma_{\parallel}=\sigma_{xy}\sin2\theta,
\qquad
\sigma_{\perp}=\sigma_{xy}\cos2\theta.
\label{eq:spin-transport-angular}
\end{equation}
A gradient along $a$ or $b$ produces a purely
transverse exchange-driven dissipative magnon spin Nernst effect,
whereas gradients at $45^\circ$ and $135^\circ$
produce purely longitudinal exchange-driven magnon spin Seebeck currents of opposite signs, see
Fig.~\ref{fig:spintransport}c.
The maximum longitudinal coefficient is
$|\sigma_{xy}|\simeq1.8$~meV/K at $100$~K,
comparable to the $1.62$ and $1.98$~meV/K
predicted for Cr$_2$Se$_2$O and Cr$_2$Te$_2$O
monolayers under the same transport
assumptions~\cite{Cui2023Magnon}.
The symmetric, purely off-diagonal form of
the spin-current tensor implies
$\sigma_{\parallel}^2+\sigma_{\perp}^2
=\sigma_{xy}^2$.
Rotating a temperature gradient of fixed
magnitude therefore redistributes the spin
current between its longitudinal and transverse
components while preserving its total magnitude,
$|\mathbf j^z|=|\sigma_{xy}|\,|\nabla T|$.

Interestingly, the direction that maximizes
the longitudinal magnon spin current differs from
that which maximizes the spin polarization
of the longitudinal magnon flux.
At $100$~K, the magnitude of the latter
reaches $57.9\%$ at $45^\circ$ and attains
its maximum of $60.4\%$ near $53.4^\circ$
in the first quadrant
(Supplementary Note~7).

To isolate the role of the exchange contrast,
we set
$J_{3,ab}^{\mathrm O}=\bar J_3+\lambda\Delta$
and
$J_{3,ab}^{\mathrm S}=\bar J_3-\lambda\Delta$,
keeping all other parameters fixed.
At $100$~K, $|\sigma_{xy}|$ vanishes at
$\lambda=0$ and increases to $0.71$ and
$1.8$~meV/K at $\lambda=0.5$ and $1$,
respectively (Fig.~\ref{fig:spintransport}d).
For the fitted model ($\lambda=1$), it increases from
$0.22$~meV/K at $50$~K to $3.6$~meV/K at
$140$~K as dispersive magnons become thermally
populated.
All coefficients scale linearly with $\tau$ within the
constant-relaxation-time approximation.

\begin{figure}[t]
 \centering
 \includegraphics[width=\columnwidth]
 {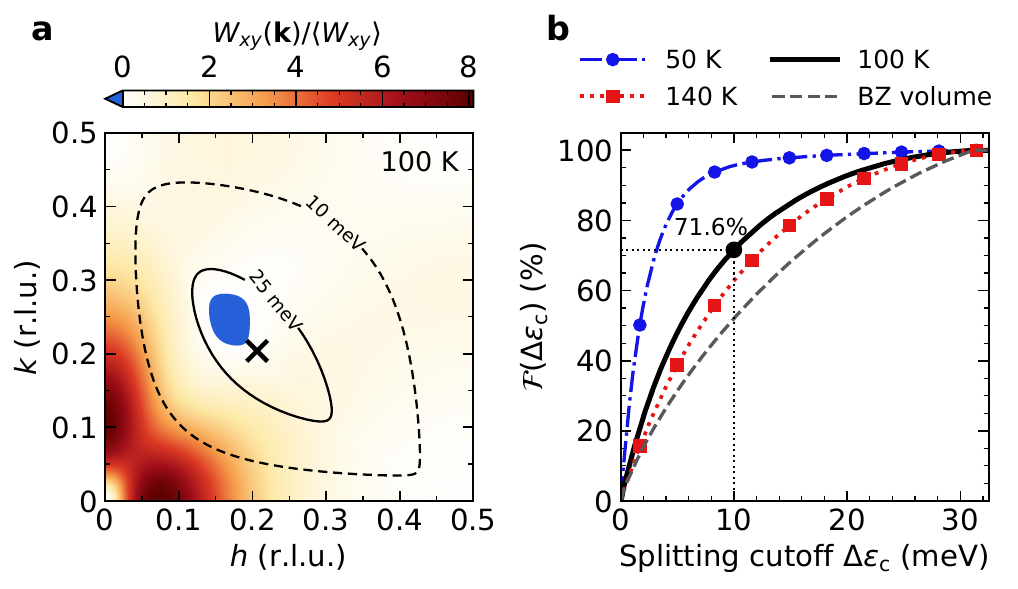}
 \caption{\textbf{Momentum dependence of magnon
 spin transport in LT CsCr$_2$S$_2$O.}
 \textbf{a},~Momentum-resolved contribution
 to $\sigma_{xy}$ [$W_{xy}(\mathbf k)$ in
 Eq.~\eqref{eq:spin-transport-coefficient}] at $100$~K, summed over all
 four magnon branches, averaged over $k_z$,
 and normalized by its Brillouin-zone mean.
 Blue marks a small region where $W_{xy}$ is weakly negative
 ($W_{xy}/\langle W_{xy}\rangle\geq-0.14$).
 The labelled dashed and solid contours indicate
 local magnon splittings of $10$ and $25$~meV,
 respectively, at $k_z=0$.
 The cross marks the maximum splitting in
 this plane.
 \textbf{b},~Cumulative fraction of the net
 $\sigma_{xy}$ arising from momenta where
 the magnitude of the local magnon splitting
 is below the cutoff $\Delta\varepsilon_{\rm c}$ [$\mathcal F(\Delta\varepsilon_{\rm c})$ in Eq.~\eqref{eq:cumulative-fraction}], at $50$, $100$,
 and $140$~K.
 The dashed grey curve represents the
 corresponding fraction of the
 three-dimensional Brillouin-zone volume.
 At $100$~K, momenta with splittings below
 $10$~meV account for $71.6\%$ of the net
 response.
 All calculations use $U=2.5$~eV and a common
 relaxation time $\tau=10$~ps.
}
 \label{fig:ccso-weight}
\end{figure}

At $100$~K, the largest contributions to the magnon 
spin current occur away from the maxima of
the magnon splitting
(Fig.~\ref{fig:ccso-weight}a).
To understand this result, we write the
energies of the $n$th magnon pair ($n=1$ acoustic, $n=2$ optical) as
$\varepsilon_n^s(\mathbf k)
=\bar\varepsilon_n(\mathbf k)+s\delta_n(\mathbf k)$,
where $s=\pm1$ labels the magnon spin and
$2|\delta_n(\mathbf k)|$ is the local energy
splitting, so that $\delta_n=\Delta\varepsilon_n/2$.
On the $k_y=0$ plane, mirror symmetry imposes
$\delta_n=\partial_{k_x}\delta_n
=\partial_{k_y}\bar\varepsilon_n=0$.
The two modes therefore have equal $x$
components of the group velocity but can
have opposite, nonzero $y$ components.
Their combined contribution to
$W_{xy}$ in
Eq.~\eqref{eq:spin-transport-coefficient}
on this plane is
\begin{equation}
W_{xy}^{(n)}\big|_{k_y=0}
=\frac{2}{\hbar^2}
\frac{\partial\bar\varepsilon_n}{\partial k_x}
\frac{\partial\delta_n}{\partial k_y}
\frac{\partial n_{\rm B}(\bar\varepsilon_n)}
{\partial T}.
\label{eq:nodal-spin-transport}
\end{equation}
The degeneracy of opposite-spin magnons on a
nodal plane does not imply identical group
velocities. In conventional antiferromagnets
with spin-degenerate magnon dispersions
throughout the Brillouin zone, both the
energies and group velocities of opposite-spin
magnons coincide, leading to cancellation of
their spin-current contributions.
In contrast, the spin-exchanging mirror symmetry
of \CCSO\ enforces equal energies on the nodal
plane while allowing opposite transverse group
velocities. Consequently, the transverse
spin-current contributions of the two
degenerate modes can add constructively.

Although the nodal plane itself has zero
volume in the continuum integral, a finite
slope of the signed splitting normal to this
plane can generate a substantial spin-current
response in its vicinity, even when the
local energy splitting is small.

At $100$~K, momenta with a local magnon
splitting below $10$~meV occupy approximately
$52\%$ of the Brillouin zone and account for
$71.6\%$ of the net spin-current response.
Momenta with a splitting above $25$~meV
account for only $2.5\%$
(Fig.~\ref{fig:ccso-weight}b).

An energy-resolved analysis further shows
that magnons with excitation energies between
$20$ and $50$~meV contribute $76.6\%$ to
the net response at $100$~K
(Supplementary Fig.~S4a).
The acoustic pair supplies approximately
$99.2\%$ of the response despite the equal
magnitudes of the acoustic and optical
splittings.
The dominant contribution, therefore, comes
from thermally populated acoustic magnons
with favourable group velocities and
relatively small local spin splittings.

The distinction between spectral splitting and
spin transport is further illustrated by their
opposite dependence on the Hubbard parameter $U$.
Increasing $U$ from $2.5$ to $4.5$~eV reduces
the peak magnon splitting along $\Gamma$--M
from $31.2$ to $26.6$~meV, while enhancing
$|\sigma_{xy}|$ by approximately $48\%$ at
$100$~K for a fixed relaxation time.
To understand this counterintuitive behaviour,
we separate the contributions arising from
changes in the magnon group velocities and
the thermal weighting of the magnon modes
(Supplementary Note~6). Increasing $U$ weakens the dominant antiferromagnetic exchange interactions
(Supplementary Table~S1), leading to a
reduction in the magnon bandwidth and
a pronounced softening of the acoustic
branches at finite momenta
(Supplementary Fig.~S2).
This softening enhances the thermal weighting
of the magnons that dominate spin transport,
despite the relatively modest reduction
in the magnon gap at $\Gamma$.
The enhanced thermal weighting associated
with magnon softening contributes $+1.75$~meV/K
per layer to the change in $\sigma_{xy}$,
outweighing the $-0.89$~meV/K contribution
from changes in the spin-weighted velocity
products.
The acoustic branches account for approximately
$95\%$ of the thermal-weighting contribution.
These results demonstrate that magnon softening
can enhance thermal spin transport even as the
maximum chiral magnon splitting decreases.

\section{Discussion}

The opposite signs of the oxygen- and sulfur-mediated exchange interactions in \CCSO\ give rise to a large spectroscopic chiral magnon splitting and a zero-field exchange-driven thermal magnon spin current. 
These two observables probe different aspects
of the magnon dispersion.
The peak separation occurs near the in-plane diagonals,
whereas much of the current is carried by thermally
populated acoustic magnons near the nodal planes.
In these regions, opposite-spin modes can have similar
energies but markedly different transverse velocities.
The large exchange contrast is responsible for
both the pronounced chiral magnon splitting and the
substantial thermal exchange-driven magnon spin-current response.
However, the efficiency of magnon spin transport
depends on both the magnitude and momentum
dependence of the splitting, together with
the thermal population of the magnon modes.
Consequently, a large peak splitting alone
does not guarantee a large magnon spin-current
response. Our results suggest that the search for efficient insulating altermagnets should consider both the symmetry of the exchange-induced splitting and its momentum dependence within the thermally accessible part of the magnon spectrum.

The splitting is large because the altermagnetic exchange is both short-ranged and of opposite sign on the two bridges. In hematite and MnTe, the measured $2$--$3$~meV splittings arise from weak long-range exchange interactions involving thirteenth-neighbour pairs in hematite~\cite{Sun2025Hematite} and tenth-neighbour pairs in MnTe~\cite{Liu2024MnTeMagnons,Alaei2025MnTe}; in \CCSO, the contrast lies in third-neighbour Cr--Cr bonds, $3.97$~\AA\ apart, and is much larger. Pressure can strengthen the contrast, as in the insulating altermagnet La$_2$O$_3$Mn$_2$Se$_2$, but even at $40$~GPa its magnon splitting and spin Seebeck response remain below those of \CCSO\ at ambient pressure~\cite{Rezaei2026La2O3Mn2Se2}. Large splittings have been predicted for the metallic altermagnets CrSb and KV$_2$Se$_2$O~\cite{Beida2025CrSbMagnons,Santos2026KV2Se2OMagnons}, where magnons coexist with electronic excitations and may experience substantial electronic damping. The insulating state of \CCSO\ should restrict
the phase space for magnon decay into
electron--hole excitations.
The activation energy of $0.196$~eV inferred
from resistivity measurements~\cite{Liu2026},
however, does not by itself determine the
momentum-dependent threshold of the electronic
spin-flip continuum or the magnon transport
lifetime.


Polarization-resolved inelastic neutron
scattering at mirror-related momenta could
test the predicted reversal of magnon
chirality~\cite{McClarty2025Neutrons}.
At the reduced wave vector $(0.2,0.2,0)$,
the model predicts acoustic modes near $33$
and $64$~meV and optical modes near $73$
and $104$~meV.
For $\mathbf Q=(0.2,0.2,L)$, a nonzero
integer $L$ provides a component of the
momentum transfer along the ordered moments
while retaining $k_z=0$ modulo a reciprocal
lattice vector.
Measurements in complementary reciprocal
zones could help resolve branches with
weak spectral weight.

For a temperature gradient along $a$, a
spin-sensitive contact on a side face
normal to $b$ could detect the transverse
spin flux polarized along $c$.
Rotating the temperature gradient would
allow the predicted angular dependence of
the longitudinal and transverse spin
currents to be tested.
Reversing the N\'eel vector reverses the
magnon spin current for a fixed laboratory spin
axis. Consequently, equal populations of
time-reversed magnetic domains can suppress
the macroscopic response.
Structural twins~\cite{Liu2026}, interfacial
spin transmission and magnon scattering
will also affect the measured signal.
For moments along $c$, the magnetic point
group $mmm$ forbids an anomalous Hall
response~\cite{Smejkal2020Hall}, making
magnon transport a complementary probe
of the altermagnetic order.

Our predictions are based on linear
spin-wave theory and a common magnon
relaxation time.
Thermal renormalization of the magnon
spectrum and mode-dependent scattering
may modify the quantitative transport
coefficients.
Within these assumptions, our results
identify ligand-dependent exchange as a
microscopic route to large magnon splitting
in bulk insulating altermagnets and establish
the importance of the momentum dependence
of the splitting for efficient thermal
spin transport.

\section{Methods}
\subsection{DFT and exchange fits}
Density functional calculations use VASP~\cite{Kresse1996VASP}, the Perdew--Burke--Ernzerhof (PBE) functional~\cite{Perdew1996PBE} and a Hubbard $U$ correction on the Cr $3d$ states~\cite{Dudarev1998}, with a plane-wave cutoff of $550$~eV and a $k$-point spacing of $0.15$~\AA$^{-1}$ (VASP KSPACING). We use the experimental $180$~K orthorhombic and $310$~K tetragonal structures~\cite{Liu2026}, with $U=2.5$, $3.5$ and $4.5$~eV for LT and $U=0$--$4.5$~eV for HT. Spin--orbit coupling is included only in the anisotropy calculations; all other calculations are spin-polarized collinear calculations without it.

The nine LT intralayer exchanges are fitted to 72 collinear configurations of a $3\times2\times1$ supercell (24 Cr, $3\times4\times6$ momentum mesh), arranged in three sets of 24. Each set varies three bond correlations while keeping the others fixed, so that three exchanges and an energy offset are fitted with equal weight. The fit uses unit vectors, with bond energies $-J_{ij}\hat{\mathbf s}_i\cdot\hat{\mathbf s}_j$. The HT exchanges are obtained in the same way from 40 configurations of a 24-Cr supercell. All configurations at a given $U$ share one supercell and $k$-mesh, so that $k$-sampling errors, important in the metallic HT phase, cancel in the fit. 

The C/G stacking energy gives $J_\perp$, divided between the two Cr types with equal $J_\perp/(S_iS_j)$.

\subsection{Wannier analysis}
We construct Wannier tight-binding Hamiltonians~\cite{Mostofi2008Wannier90} from the DFT bands, with 38 orbitals per spin (20 Cr $d$, 12 S $p$, and 6 O $p$), an $8\times8\times6$ mesh, and a frozen energy window extending $1.4$~eV above the Fermi level. They serve two purposes. First, TB2J~\cite{He2021TB2J} computes the exchanges from these Hamiltonians at $U=2.5$~eV. Second, effective Cr--Cr hoppings through the O and S bridges, obtained by eliminating the ligand orbitals, show which exchange channels each bridge opens (Supplementary Note~4).

\subsection{Spin waves}
Linear spin-wave spectra and dynamical correlation tensors about the C-type state are calculated with SpinW~\cite{Toth2015SpinW}. 
The axial symmetry of Eq.~\eqref{eq:spin-hamiltonian}
implies $[\mathcal H,S^z_{\rm tot}]=0$, where
$S^z_{\rm tot}=\sum_i S_i^z$ is dimensionless.
Each one-magnon eigenstate can therefore be chosen
to carry angular momentum $\hbar s_{\nu\mathbf{k}}$,
with $s_{\nu\mathbf{k}}=\Delta S^z_{\rm tot}=\pm1$.
The acoustic and optical labels refer to the lower
and upper energies within each spin sector.
This assignment remains well defined at crossings
of opposite-spin modes.
Splitting maps use a $201\times201$ mesh in the $(h,k,0)$ plane; maximum splittings are taken along $\Gamma$--M. The robustness tests change one ingredient at a time: $U$ ($3.5$ and $4.5$~eV), the spin lengths ($S_a=S_b=7/4$, or $S_i=m_i/2$ with the DFT moments, $S_a=1.74$ and $S_b=1.45$), or the intralayer exchanges (replaced by the TB2J set; Supplementary Table~S5).

The HT reference uses $U=0$, $S=3/2$ on both Cr sites and $D=-0.071$~meV. We choose $U=0$ because only for $U\leq2$~eV does C-type order lie below a competing $2a\times2a$ state (Supplementary Note~3).

\subsection{Monte Carlo}

Classical Monte Carlo simulations use ESpinS~\cite{Rezaei2022ESpinS} with unit-length classical spins and the $J_{ij}$ of Supplementary Table~S1, $10\times10\times8$ supercells (3200 spins), parallel tempering, and $10^6$--$2\times10^6$ steps per temperature. Ordering temperatures are taken from the heat-capacity maxima, and C-type order is identified from the corresponding staggered magnetization.

\subsection{Spin transport}
The calculation for
Fig.~\ref{fig:spintransport} includes all
four magnon branches on a
$400\times400\times304$ midpoint momentum mesh.
Group velocities are evaluated using
periodic finite differences along
branches of fixed magnon spin.
For a Zeeman coupling of the form
$\mathcal H_Z=-g\mu_{\rm B}B_zS^z_{\rm tot}$
with $g=2$, the spin of a resolved
magnon mode satisfies
\[
s_{\nu\mathbf k}
=-\frac{1}{g\mu_{\rm B}}
\left.
\frac{\partial\varepsilon_{\nu\mathbf k}}
{\partial B_z}
\right|_{B_z=0},
\]
evaluated with a field step
$\delta B=10^{-4}$~T.
The spin Hamiltonian and relaxation time
are taken to be temperature independent.
The momentum- and energy-resolved analyses
in Fig.~\ref{fig:ccso-weight} and
Supplementary Fig.~S4 use the same
spin-resolved branches, velocities and mesh.
On this mesh, the acoustic and optical pairs
contribute $1.779$ and $0.015$~meV/K to
$|\sigma_{xy}|$ at $100$~K.

The cumulative fraction of the net
$\sigma_{xy}$ shown in
Fig.~\ref{fig:ccso-weight}b is
\begin{equation}
\mathcal F(\Delta\varepsilon_{\rm c})=
\frac{\sum_{\mathbf k}W_{xy}(\mathbf k)\,
\Theta\!\left(\Delta\varepsilon_{\rm c}-
|\Delta\varepsilon_1(\mathbf k)|\right)}
{\sum_{\mathbf k}W_{xy}(\mathbf k)},
\label{eq:cumulative-fraction}
\end{equation}
where $W_{xy}(\mathbf k)$ is defined in
Eq.~\eqref{eq:spin-transport-coefficient},
$\Theta$ is the Heaviside step function, and
$\Delta\varepsilon_1(\mathbf k)$ is the
acoustic-pair splitting evaluated at each
three-dimensional momentum.

\section{Data availability}
The data that support the findings of this study, including the DFT total energies, fitted exchange parameters, Wannier Hamiltonians, and spin-wave and transport outputs, are available from the corresponding author upon reasonable request.

\section{Author contributions}
N.R. proposed the project, performed the DFT, exchange, spin-wave, Monte Carlo and transport calculations, including the momentum- and energy-resolved analysis, and wrote the first draft of the manuscript. A.Q. developed the analytical spin-wave theory and provided recommendations on the spin-resolved transport analysis. M.A. provided guidance and recommendations throughout the project. All authors interpreted and discussed the results and revised the manuscript.

\section{Acknowledgments}
A.Q. was supported by the Research Council of Norway through Grant Nos. 353919 and 361800 ``QTransMag'', and Grant No. 262633 ``QuSpin''.

\bibliography{references}

\clearpage
\onecolumngrid
\setcounter{equation}{0}
\setcounter{figure}{0}
\setcounter{table}{0}
\renewcommand{\thetable}{S\arabic{table}}
\renewcommand{\thefigure}{S\arabic{figure}}
\renewcommand{\theequation}{S\arabic{equation}}
\renewcommand{\theHtable}{S\arabic{table}}
\renewcommand{\theHfigure}{S\arabic{figure}}
\renewcommand{\theHequation}{S\arabic{equation}}
\begin{center}
{\Large\bfseries Supplementary Information}\\[4pt]
{\large Large chiral magnon splitting and exchange-driven
thermal spin transport in the insulating altermagnet CsCr$_2$S$_2$O}
\end{center}
\section*{Supplementary Note 1: Exchange parameters and their dependence on $U$}

Table~\ref{tab:exchange-sm} lists the exchange parameters of the LT and HT phases. All $J$ are unit-spin bond energies, $E_{ij}=-J_{ij}\,\hat{\mathbf s}_i\cdot\hat{\mathbf s}_j$, with each bond counted once. The classical Monte Carlo simulations use these $J_{ij}$ directly with unit-length spins. $T_{\mathrm N}^{\mathrm{MC}}$ is the heat-capacity maximum of classical Monte Carlo simulations of the LT models. The diagonal
exchange contrast is defined as
$\Delta=(J_{3,ab}^{\mathrm O}
-J_{3,ab}^{\mathrm S})/2$
for the LT phase and
$\Delta=(J_2^{\mathrm O}
-J_2^{\mathrm S})/2$
for the HT tetragonal phase.
 $J_\perp$ are effective interlayer couplings and $D$ is the single-ion anisotropy; $D<0$ gives an easy axis along $c$.
\begin{table}[htbp]
  \centering
  \small
  \caption{\textbf{Exchange parameters of CsCr$_2$S$_2$O from DFT$+U$} (meV, unit spins; bond lengths in \AA; transition temperature in Kelvin).}
  \label{tab:exchange-sm}
  \begin{tabular}{ll rrr rrrr}
    \toprule
    & & \multicolumn{3}{c}{LT ($Pmam$)} & \multicolumn{4}{c}{HT ($P4/mmm$)} \\
    \cmidrule(lr){3-5}\cmidrule(lr){6-9}
    LT bond & HT bond & $U=2.5$ & $3.5$ & $4.5$ & $U=0$ & $2.5$ & $3.5$ & $4.5$ \\
    \midrule
    $J_{1,aa}$ (2.80) & \multirow{3}{*}{$J_1$ (2.81)} & $-$55.51 & $-$52.89 & $-$48.38 & \multirow{3}{*}{$-$51.84} & \multirow{3}{*}{$-$29.21} & \multirow{3}{*}{$-$20.18} & \multirow{3}{*}{$-$12.15} \\
    $J_{1,bb}$ (2.80) & & $-$36.43 & $-$31.91 & $-$29.28 & & & & \\
    $J_{2,ab}$ (2.81) & & $-$31.86 & $-$25.12 & $-$19.96 & & & & \\
    [4pt]
    $J_{3,ab}^{\mathrm{O}}$ (3.97) & $J_2^{\mathrm{O}}$ (3.97) & $-$22.24 & $-$19.50 & $-$17.52 & $-$18.98 & $-$25.47 & $-$24.92 & $-$23.42 \\
    $J_{3,ab}^{\mathrm{S}}$ (3.97) & $J_2^{\mathrm{S}}$ (3.97) & 21.87 & 20.79 & 18.97 & 14.26 & 20.83 & 19.80 & 19.45 \\
    [4pt]
    $J_{4,aa}$ (5.60) & \multirow{4}{*}{$J_3$ (5.62)} & 1.08 & 0.66 & 0.82 & \multirow{4}{*}{$-$3.78} & \multirow{4}{*}{0.16} & \multirow{4}{*}{0.06} & \multirow{4}{*}{0.24} \\
    $J_{4,bb}$ (5.60) & & 0.41 & 1.10 & 0.12 & & & & \\
    $J_{5,aa}$ (5.63) & & $-$3.62 & $-$2.57 & $-$1.75 & & & & \\
    $J_{5,bb}$ (5.63) & & $-$1.07 & $-$1.19 & $-$0.63 & & & & \\
    [4pt]
    -- & $J_4$ (6.28) & -- & -- & -- & 0.79 & 3.00 & 2.43 & 2.31 \\
    \midrule
    $J_{\perp a}$ (7.41) & \multirow{2}{*}{$J_{\perp}$ (7.44)} & 0.58 & 0.49 & 0.42 & \multirow{2}{*}{2.24} & \multirow{2}{*}{1.65} & \multirow{2}{*}{1.63} & \multirow{2}{*}{1.66} \\
    $J_{\perp b}$ (7.41) & & 0.33 & 0.27 & 0.24 & & & & \\
    \midrule
    \multicolumn{2}{l}{$D$ (meV)} & $-$0.063 & $-$0.067 & $-$0.069 & $-$0.071 & $-$0.093 & $-$0.098 & $-$0.116 \\
   \multicolumn{2}{l}{$\Delta$ (meV)} & $-$22.06 & $-$20.15 & $-$18.25 & $-$16.62 & $-$23.15 & $-$22.36 & $-$21.44 \\
    \multicolumn{2}{l}{$T_{\mathrm N}^{\mathrm{MC}}$ (K)} & 270 & 239 & 210 & -- & -- & -- & -- \\
    \bottomrule
  \end{tabular}
\end{table}



\section*{Supplementary Note 2: Comparison with TB2J exchanges}

Table~\ref{tab:tb2j} compares the fitted LT exchanges with those from TB2J, calculated from the Wannier Hamiltonians at $U=2.5$~eV (38 orbitals per spin; Methods).

\begin{table}[htbp]
  \centering
  \small
  \caption{\textbf{Fitted and TB2J exchanges of the LT phase} ($U=2.5$~eV; meV, unit spins).}
  \label{tab:tb2j}
  \begin{tabular}{lrrrrrrrrr}
    \toprule
    & $J_{1,aa}$ & $J_{1,bb}$ & $J_{2,ab}$ & $J_{3,ab}^{\mathrm O}$ & $J_{3,ab}^{\mathrm S}$ & $J_{4,aa}$ & $J_{4,bb}$ & $J_{5,aa}$ & $J_{5,bb}$ \\
    \midrule
    Fit   & $-$55.51 & $-$36.43 & $-$31.86 & $-$22.24 & 21.87 & 1.08 & 0.41 & $-$3.62 & $-$1.07 \\
    TB2J  & $-$65.46 & $-$32.52 & $-$25.44 & $-$22.19 & 16.50 & 4.19 & 1.23 & $-$1.52 & 1.22 \\
    \bottomrule
  \end{tabular}
\end{table}
\section*{Supplementary Note 3: Ground state of the HT phase and choice of $U$}

\begin{figure}[htbp]
  \centering
  \includegraphics[width=0.75\textwidth]{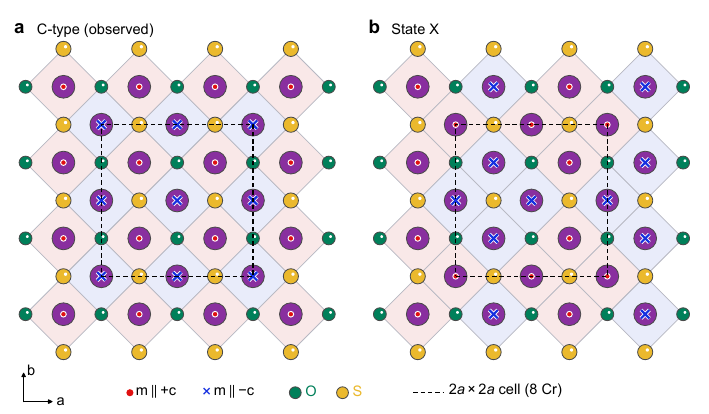}
  \caption{\textbf{Competing magnetic states of the HT Cr plane.} \textbf{a},~C-type order: all $J_1$ bonds are satisfied, but every Cr--O--Cr and Cr--S--Cr chain connects parallel spins. \textbf{b},~State X: every Cr--O--Cr bond connects antiparallel spins and every Cr--S--Cr bond parallel spins. The black dashed square marks the $2a\times2a$ cell containing eight Cr sites used for the DFT energy comparison.}
  \label{fig:stateX}
\end{figure}

Among the 40 configurations used to fit the HT exchanges, one collinear configuration lies below C-type order at $U\geq3.5$~eV and is nearly degenerate with it at $U=2.5$~eV. A search of $2a\times2a$ cells (8 Cr) with the fitted exchanges then identified state X, in which all $J_2^{\mathrm O}$ bonds are antiparallel and all $J_2^{\mathrm S}$ bonds are parallel, while half of the $J_1$ bonds are frustrated (Fig.~\ref{fig:stateX}). Table~\ref{tab:HT-X} compares its DFT energy with that of C-type order in the same cell. Among the sampled values of $U$, C-type
order lies below state X at $U=0$ and
$2$~eV.
State X is lower in energy at $U=2.5$,
$3.5$ and $4.5$~eV.

\begin{table}[htbp]
  \centering
  \small
  \caption{\textbf{Energy of state X relative to C-type order in the HT phase} (DFT$+U$, eight-Cr $2a\times2a$ cell).}
  \label{tab:HT-X}
  \begin{tabular}{lccccc}
    \toprule
    $U$ (eV) & 0 & 2 & 2.5 & 3.5 & 4.5 \\
    \midrule
    $E_{\mathrm X}-E_{\mathrm C}$ (meV/Cr) & $+48.6$ & $+1.3$ & $-6.9$ & $-22.0$ & $-34.0$ \\
    \bottomrule
  \end{tabular}
\end{table}

\section*{Supplementary Note 4: Effective Cr--Cr hopping through O and S}

To see why the two diagonal bridges give opposite exchange signs, we use the Wannier Hamiltonians. For each bridge we remove the ligand orbitals $L$ and calculate the effective hopping between the two Cr sites through them,
\[
T_{ab}^{L}(E)=H_{aL}\,(EI-H_{LL})^{-1}H_{Lb},
\]
at the Fermi level $E=E_{\mathrm F}$, placed in the middle of the gap. We then divide the Cr $d$ orbitals of each site into mostly occupied and mostly empty ones, using the natural orbitals of the local density matrix (occupation above or below $0.5$), and measure each block of $T_{ab}^{L}$ by its Frobenius norm.

Virtual hopping between singly occupied
orbitals favours antiferromagnetic
superexchange.
Virtual hopping from an occupied orbital
on one site to an empty orbital on the
other can favour ferromagnetic exchange
through Hund's coupling.
For the linear Cr--O--Cr bridge
($180^\circ$), the largest hopping block
connects occupied orbitals.
For the bent Cr--S--Cr bridge
($103^\circ$), the largest block connects
occupied and empty orbitals
(Table~\ref{tab:hopping}).
For ligand-mediated hopping alone, the
occupied--occupied hopping norm is $2.01$
times larger through O than through S.
The occupied--empty hopping norm is
$12.38$ times larger through S than
through O.
Including direct Cr--Cr hopping preserves
this hierarchy, with corresponding ratios
of $3.39$ and $12.45$, respectively.
These majority-spin hopping norms provide
qualitative evidence for the dominant
exchange channels.

\begin{table}[htbp]
  \centering
  \small
  \caption{\textbf{Effective majority-spin Cr$_a$--Cr$_b$ hopping through the diagonal bridges} (eV, Frobenius norms at $E=E_{\mathrm F}$; $U=2.5$~eV).}
  \label{tab:hopping}
  \begin{tabular}{lcccc}
    \toprule
    & \multicolumn{2}{c}{Occupied $\to$ occupied (AFM)} & \multicolumn{2}{c}{Occupied $\to$ empty (FM)} \\
    \cmidrule(lr){2-3}\cmidrule(lr){4-5}
    & via O & via S & via O & via S \\
    \midrule
    Ligand-mediated & 0.299 & 0.149 & 0.026 & 0.322 \\
    With direct Cr--Cr hopping & 0.397 & 0.117 & 0.031 & 0.386 \\
    \bottomrule
  \end{tabular}
\end{table}

\section*{Supplementary Note 5: Robustness of the magnon splitting}

\begin{figure}[htbp]
  \centering
  \includegraphics[width=\textwidth]{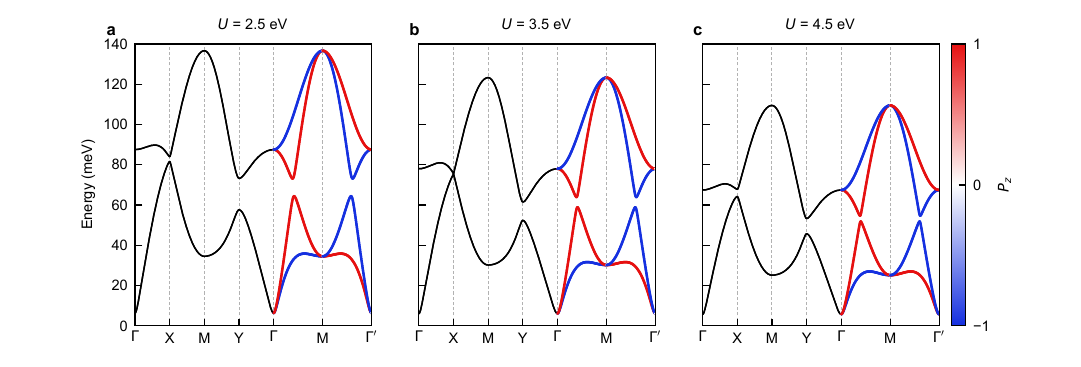}
  \caption{\textbf{LT magnon dispersion for \textbf{a},~$U=2.5$, \textbf{b},~$3.5$ and \textbf{c},~$4.5$~eV.} Along $\Gamma$--M--$\Gamma'$ the colour gives the circular polarization $P_z$.}
  \label{fig:robust}
\end{figure}

Table~\ref{tab:robust} lists the peak LT
magnon splitting along $\Gamma$--M when
one ingredient of the reference model
is varied at a time.
The $d_{xy}$ symmetry persists in all cases.
Figure~\ref{fig:robust} shows the magnon
dispersions for the three values of $U$.

\begin{figure}[htbp]
  \centering
  \includegraphics[width=0.5\textwidth]{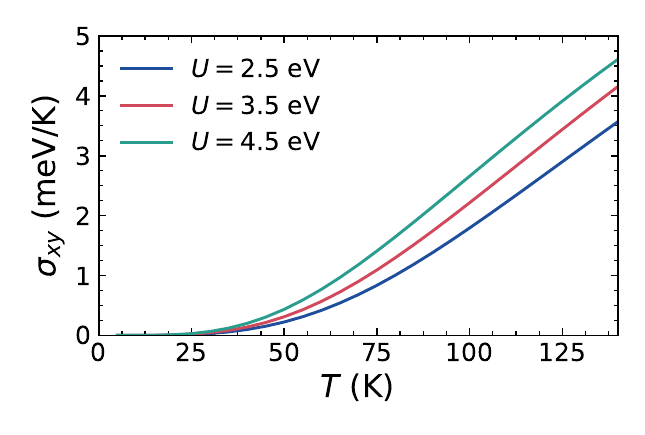}
  \caption{\textbf{Off-diagonal thermal
spin-current coefficient of the LT phase.}
Temperature dependence of $\sigma_{xy}$
for $U=2.5$, $3.5$ and $4.5$~eV at
$\tau=10$~ps, per magnetic layer.}
  \label{fig:sigmaxy_vs_U}
\end{figure}

At $100$~K, Fig.~\ref{fig:sigmaxy_vs_U}
gives $|\sigma_{xy}|=1.79$, $2.22$ and
$2.66$~meV/K per magnetic layer for
$U=2.5$, $3.5$ and $4.5$~eV, respectively.
Increasing $U$ modifies both the magnon
group velocities and thermal occupations.
The resulting increase in the spin-current
response occurs despite a reduction in
the peak magnon splitting.

\begin{table}[htbp]
  \centering
  \small
\caption{\textbf{Peak LT magnon splitting
along $\Gamma$--M at $k_z=0$ for different
model choices.}
The reference model uses the fitted
exchanges at $U=2.5$~eV, $S_a=2$ and
$S_b=3/2$.
In the TB2J calculation, only the
intralayer exchange parameters are
replaced.}
  \label{tab:robust}
  \begin{tabular}{cllcc}
    \toprule
    $U$ (eV) & Exchanges & Spin lengths & $\Delta$ (meV) & Max.\ splitting (meV) \\
    \midrule
    2.5 & Fit & $S_a=2$, $S_b=3/2$ & $-22.06$ & 31.2 \\
    3.5 & Fit & $S_a=2$, $S_b=3/2$ & $-20.15$ & 29.5 \\
    4.5 & Fit & $S_a=2$, $S_b=3/2$ & $-18.25$ & 26.6 \\
    2.5 & Fit & $S_a=S_b=7/4$ & $-22.06$ & 29.8 \\
    2.5 & Fit & $S_i=m_i/2$ ($S_a=1.74$, $S_b=1.45$) & $-22.06$ & 38.2 \\
    2.5 & TB2J (in-plane) & $S_a=2$, $S_b=3/2$ & $-19.34$ & 24.0 \\
    \bottomrule
  \end{tabular}
\end{table}

\section*{Supplementary Note 6: Analytical magnon
spectrum and transport}

\textbf{Spin-wave dynamical matrix.}
We expand the spin Hamiltonian in Eq.~(1) of the main text
about the C-type magnetic order of the orthorhombic LT phase
shown in Fig.~1a of the main text.
Within linear spin-wave theory, we introduce
Holstein--Primakoff bosons and include the basis
positions in the Fourier phases.
We use the operator basis
\begin{equation}
 \Psi_{\mathbf k}=
 \bigl(a_{\uparrow,\mathbf k},b_{\uparrow,\mathbf k},
 a^\dagger_{\downarrow,-\mathbf k},
 b^\dagger_{\downarrow,-\mathbf k}\bigr)^{\mathsf T}.
 \label{eq:s7-basis}
\end{equation}
Here $a$ and $b$ label the two crystallographically
inequivalent Cr sites (Cr$_a$, Cr$_b$), and the arrows denote the
directions of their ordered moments.
For compactness, we define
\begin{equation}
 x=k_xa,\quad y=k_yb,\quad z=k_zc,\quad
 r=\sqrt{S_aS_b},\quad
 c_x=\cos(x/2),\quad c_y=\cos(y/2).
 \label{eq:s7-phases}
\end{equation}
The linear spin-wave dynamical matrix takes the form
\begin{align}
 L(\mathbf k)&=
 \begin{pmatrix}
 A_+&B\\
 -B&-A_-
 \end{pmatrix},
 \label{eq:s7-L}\\
 A_\pm&=
 \begin{pmatrix}
 d_a&m\pm\lambda u\\
 m\pm\lambda u&d_b
 \end{pmatrix},
 \qquad
 B=-2\begin{pmatrix}
 J_{1,aa}c_x/S_a&J_{2,ab}c_y/r\\
 J_{2,ab}c_y/r&J_{1,bb}c_x/S_b
 \end{pmatrix},
 \label{eq:s7-blocks}\\
 m(\mathbf k)&=-\frac{4\bar J_3}{r}c_xc_y,
 \qquad
 u(\mathbf k)=\frac{4\Delta}{r}
 \sin(x/2)\sin(y/2),
 \label{eq:s7-mu}
\end{align}
where, for $i=a,b$,
\begin{equation}
 d_i=\frac{2}{S_i}\bigl[
 -J_{1,ii}-J_{2,ab}+2\bar J_3
 +J_{4,ii}(1-\cos x)+J_{5,ii}(1-\cos y)
 +J_{\perp i}(1-\cos z)\bigr]-2DS_i .
 \label{eq:s7-diag}
\end{equation}
The dimensionless parameter $\lambda$ scales
the diagonal exchange contrast at fixed
$\bar J_3$, with $\lambda=1$ corresponding
to the fitted Hamiltonian and $\lambda=0$
to equal O- and S-mediated diagonal exchanges.
The signs on $A_\pm$ distinguish the two ordered
spin environments.
The matrix element $m(\mathbf k)$ originates from
the mean diagonal exchange, whereas $u(\mathbf k)$
originates from the exchange contrast and is identical
to the expression in Eq.~(5) of the main text.
The interchange of the O- and S-mediated exchange
paths between the two spin environments gives rise
to the opposite signs of $\lambda u(\mathbf k)$
in the two normal blocks of
Eq.~\eqref{eq:s7-blocks}.

\textbf{Spin sectors and magnon splitting.}
The axial spin-rotation symmetry of the Hamiltonian
in Eq.~(1) of the main text implies conservation of
the total spin projection along the $z$ axis.
We label each magnon branch by $\nu=(s,n)$, where
$s=s_{\nu\mathbf k}=\Delta S^z_{\rm tot}=\pm1$
is the magnon spin in units of $\hbar$.
Within each spin sector, $n=1$ and $n=2$ denote
the acoustic and optical branches, respectively.

In the basis of Eq.~\eqref{eq:s7-basis}, positive
eigenvalues describe spin-lowering excitations.
The absolute values of negative eigenvalues give
the energies of spin-raising excitations at
$-\mathbf k$.
Inversion symmetry allows both sets of physical
excitation energies to be represented at the same
momentum. The eigenvalue problem therefore reads
\begin{equation}
 L(\mathbf k)w_{\nu\mathbf k}
 =\xi_{\nu\mathbf k}w_{\nu\mathbf k},
 \qquad
 \xi_{\nu\mathbf k}=-s\,\varepsilon_{s,n}(\mathbf k),
 \qquad
 \varepsilon_{\nu\mathbf k}
 =\varepsilon_{s,n}(\mathbf k)
 =|\xi_{\nu\mathbf k}|.
 \label{eq:s7-eigen}
\end{equation}

Since the two normal blocks $A_+$ and $A_-$
have identical diagonal elements,
\begin{equation}
 \operatorname{Tr}L
 =\operatorname{Tr}A_+-\operatorname{Tr}A_-=0 .
 \label{eq:s7-trace}
\end{equation}
The sum of the acoustic and optical magnon
energies is therefore identical in the two
spin sectors at each momentum.
Suppressing the momentum argument for brevity,
we obtain
\begin{align}
 \mathcal E&\equiv
 \varepsilon_{+,1}+\varepsilon_{+,2}
 =\varepsilon_{-,1}+\varepsilon_{-,2},
 \label{eq:s7-sum}\\
 \Delta\varepsilon_n&\equiv
 \varepsilon_{+,n}-\varepsilon_{-,n},
 \qquad
 \Delta\varepsilon_2=-\Delta\varepsilon_1 .
 \label{eq:s7-split}
\end{align}
Equation~\eqref{eq:s7-split} explains the equal
magnitudes and opposite signs of the acoustic
and optical magnon splittings shown in Fig.~3b
of the main text.
This relation follows from the equal traces
of the two normal blocks of the present
spin-wave Hamiltonian.

\textbf{Analytical magnon dispersion.}
The vanishing trace in Eq.~\eqref{eq:s7-trace}
eliminates the cubic term in the characteristic
polynomial of the dynamical matrix,
\begin{align}
 \det(\xi I_4-L)&=\xi^4-P\xi^2-Q\xi+R,
 \label{eq:s7-polynomial}\\
 P&=\frac12\operatorname{Tr}L^2,\qquad
 Q=\frac13\operatorname{Tr}L^3,\qquad
 R=\det L .
 \label{eq:s7-invariants}
\end{align}
Here $I_4$ is the four-dimensional identity matrix,
and the momentum dependence of $P$, $Q$ and $R$
is implicit.

For the dynamical matrix in Eq.~\eqref{eq:s7-L},
the coefficient of the term odd in $\xi$
takes the particularly simple form
\begin{equation}
 Q(\mathbf k)=4\lambda u(\mathbf k)
 \left[(d_a+d_b)m-(B_{11}+B_{22})B_{12}\right].
 \label{eq:s7-Q}
\end{equation}
The expression in square brackets is proportional
to $c_xc_y$. Consequently, $Q(\mathbf k)$ contains
the factor $\sin(k_xa)\sin(k_yb)$, which changes
sign under either $k_x\rightarrow-k_x$ or
$k_y\rightarrow-k_y$ and vanishes on the
in-plane axes and Brillouin-zone boundaries.
This establishes the $d_{xy}$ symmetry of the
magnon splitting shown in Fig.~3b of the main text.

Reversing the sign of $\Delta$ at fixed $\bar J_3$
changes the sign of $Q$ while leaving $P$ and $R$
unchanged, thereby interchanging the two
opposite-spin magnon dispersions.

To obtain the four magnon energies analytically,
we factorize the characteristic polynomial using
the common energy sum defined in
Eq.~\eqref{eq:s7-sum},
\begin{equation}
 \det(\xi I_4-L)
 =\prod_{s=\pm1}
 \left(\xi^2+s\mathcal E\xi+p_s\right),
 \qquad
 p_s=\varepsilon_{s,1}\varepsilon_{s,2}.
 \label{eq:s7-factor}
\end{equation}
Comparing the coefficients in
Eqs.~\eqref{eq:s7-polynomial}
and~\eqref{eq:s7-factor} gives
\begin{equation}
 p_s=\frac12\left(
 \mathcal E^2-P+\frac{sQ}{\mathcal E}
 \right),
 \qquad
 p_+p_-=R .
 \label{eq:s7-products}
\end{equation}
For a stable magnon spectrum, $\mathcal E^2$
is the largest real root of the cubic equation
\begin{equation}
 t(t-P)^2-4Rt-Q^2=0 .
 \label{eq:s7-cubic}
\end{equation}
Introducing the auxiliary quantities
$\mathcal I$ and $\phi$, the corresponding
solution can be written as
\begin{align}
 \mathcal I&=P^2+12R,
 \qquad
 \phi=\frac13\arccos\left(
 \frac{-2P^3+72PR+27Q^2}
 {2\mathcal I^{3/2}}\right),
 \label{eq:s7-angle}\\
 \mathcal E&=
 \sqrt{\frac23\left(
 P+\sqrt{\mathcal I}\cos\phi
 \right)} .
 \label{eq:s7-energy-sum}
\end{align}
Here, the principal value of the inverse cosine
is used.

The four positive magnon excitation energies
are therefore
\begin{equation}
 \varepsilon_{s,n}(\mathbf k)=
 \frac12\left[
 \mathcal E+(-1)^n
 \sqrt{2P-\mathcal E^2
 -\frac{2sQ}{\mathcal E}}
 \right] .
 \label{eq:analytical-dispersion}
\end{equation}

Equation~\eqref{eq:analytical-dispersion}
shows explicitly that the spin dependence
of the magnon energies enters through the
term proportional to $sQ$.
Whenever $Q(\mathbf k)=0$, the opposite-spin
branches become degenerate and
Eq.~\eqref{eq:analytical-dispersion} reduces to
\begin{equation}
 \varepsilon_{s,n}(\mathbf k)=
 \sqrt{\frac{P+(-1)^n\sqrt{P^2-4R}}{2}}.
 \label{eq:s7-degenerate}
\end{equation}

For $\lambda=0$, this degeneracy extends
throughout the Brillouin zone, reproducing
the dashed curves in Fig.~3a of the main text.
For $\lambda=1$,
Eq.~\eqref{eq:analytical-dispersion}
gives acoustic and optical doublets at
$6.34$ and $87.53$~meV at $\Gamma$,
respectively, and a maximum magnon energy
of $136.6$~meV in the $k_z=0$ plane.
The magnitude of the magnon splitting reaches
$31.2$~meV near $(0.205,0.205,0)$ in reciprocal
lattice units, in agreement with
Figs.~3a and~3b of the main text.

\textbf{Group velocities and spin transport.}
We independently evaluate the sheet spin-current
coefficient in Eq.~(6) of the main text using
the exchange parameters in Supplementary
Table~\ref{tab:exchange-sm}.

Introducing the bosonic metric $G$ and the
Hermitian spin-wave matrix $H$, we write
\begin{equation}
 G=\operatorname{diag}(1,1,-1,-1),
 \qquad
 H=GL,
 \qquad
 H w_{\nu\mathbf k}
 =\xi_{\nu\mathbf k}G w_{\nu\mathbf k}.
 \label{eq:s7-metric}
\end{equation}
For a stable mode, the sign of its $G$-norm
equals the sign of $\xi_{\nu\mathbf k}$.
Differentiating the generalized eigenvalue
equation in Eq.~\eqref{eq:s7-metric} within
a fixed spin sector gives the analytical
group velocity
\begin{equation}
 \hbar v_{\nu i}
 =\frac{\partial\varepsilon_{\nu\mathbf k}}
 {\partial k_i}
 =\frac{
 w_{\nu\mathbf k}^\dagger
 (\partial_{k_i}H)
 w_{\nu\mathbf k}}
 {|w_{\nu\mathbf k}^\dagger
 G w_{\nu\mathbf k}|},
 \qquad i=x,y .
 \label{eq:s7-velocity}
\end{equation}

At a crossing of opposite-spin branches,
the two modes can have equal energies and
opposite nonzero group velocities normal to
the nodal plane, as illustrated by Eq.~{(8)}
of the main text.
Sorting all four modes solely by energy
before taking finite differences can
interchange the spin sectors across a
crossing and artificially suppress the
corresponding velocity component.
The spin-resolved formulation in
Eq.~\eqref{eq:s7-velocity} avoids this
ambiguity.

\textbf{Numerical convergence.}
For $U=2.5$~eV, $\lambda=1$, $T=100$~K and
$\tau=10$~ps, we compare the analytical
group velocities in Eq.~\eqref{eq:s7-velocity}
with periodic central differences evaluated
within each spin sector.

On $N\times N\times20$ momentum meshes that
include the in-plane nodal lines and use
midpoint sampling along $k_z$, the
finite-difference estimates of
$|\sigma_{xy}|$ are $1.7916$, $1.7935$,
$1.7940$ and $1.7941$~meV/K for $N=100$,
$200$, $400$ and $600$, respectively.
The analytical group velocities yield
$|\sigma_{xy}|=1.7942$~meV/K on a
$420\times420\times36$ midpoint mesh,
demonstrating convergence of the
spin-resolved finite-difference calculation.


Using analytical group velocities on a
$270\times270\times24$ midpoint mesh at
the same temperature and relaxation time
gives $|\sigma_{xy}|=2.216$ and
$2.657$~meV/K for $U=3.5$ and $4.5$~eV,
respectively.
The calculated spin-current coefficient
therefore increases by approximately $48\%$
as $U$ increases from $2.5$ to $4.5$~eV,
despite the reduction in the maximum magnon
splitting along $\Gamma$--M from $31.2$
to $26.6$~meV
(Supplementary Table~\ref{tab:robust}).

\textbf{Origin of the enhancement of spin transport
with increasing $U$.}
To identify the microscopic origin of the
increase in $|\sigma_{xy}|$ with $U$, we
separate the changes in the magnon velocity
products and the thermal weighting entering
Eq.~(6) of the main text.
For each magnon mode, we define
\begin{equation}
V_{\nu\mathbf k}
=s_{\nu\mathbf k}v_{\nu x}v_{\nu y},
\qquad
f_{\nu\mathbf k}
=\frac{\partial n_{\rm B}
(\varepsilon_{\nu\mathbf k})}{\partial T}.
\label{eq:velocity-thermal-factors}
\end{equation}
The momentum-resolved transport weight
is then
\begin{equation}
W_{xy}(\mathbf k)
=\sum_\nu V_{\nu\mathbf k}f_{\nu\mathbf k}.
\label{eq:weight-factorization}
\end{equation}

We compare the two calculations at
$U_1=2.5$~eV and $U_2=4.5$~eV, matching
magnon modes at fixed momentum, spin sector
and branch index.
For any mode-dependent quantity $X$, we define
\begin{equation}
\delta X=X(U_2)-X(U_1),
\qquad
\bar X=\frac{X(U_2)+X(U_1)}{2}.
\label{eq:U-difference-average}
\end{equation}
Suppressing the mode and momentum indices,
the change in the transport integrand
satisfies the exact identity
\begin{equation}
\delta(Vf)=\bar f\,\delta V+\bar V\,\delta f.
\label{eq:transport-decomposition}
\end{equation}
Accordingly, the change in the spin-current
coefficient can be decomposed as
\begin{equation}
\delta\sigma_{xy}
=\delta\sigma_{xy}^{(v)}
+\delta\sigma_{xy}^{(\mathrm{th})},
\label{eq:sigma-decomposition}
\end{equation}
where
\begin{align}
\delta\sigma_{xy}^{(v)}
&=\frac{\tau\hbar}{N_{\mathbf k}A_{\rm cell}}
\sum_{\nu,\mathbf k}
\bar f_{\nu\mathbf k}\,
\delta V_{\nu\mathbf k},
\label{eq:sigma-velocity}\\
\delta\sigma_{xy}^{(\mathrm{th})}
&=\frac{\tau\hbar}{N_{\mathbf k}A_{\rm cell}}
\sum_{\nu,\mathbf k}
\bar V_{\nu\mathbf k}\,
\delta f_{\nu\mathbf k}.
\label{eq:sigma-thermal}
\end{align}
This symmetric decomposition separates the change
in $\sigma_{xy}$ between the two fitted models
into contributions from changes in the spin-weighted
velocity products and thermal weighting, respectively.
Both factors depend on the underlying magnon
dispersion.

Using the analytical group velocities on a
$270\times270\times24$ midpoint mesh at
$T=100$~K and $\tau=10$~ps, we obtain
\begin{align}
\delta\sigma_{xy}^{(v)}
&\simeq-0.89~\mathrm{meV/K},\\
\delta\sigma_{xy}^{(\mathrm{th})}
&\simeq+1.75~\mathrm{meV/K},
\end{align}
yielding a net enhancement of
\begin{equation}
\delta\sigma_{xy}
\simeq+0.86~\mathrm{meV/K}
\end{equation}
per magnetic layer for the magnetic domain
considered in Fig.~4 of the main text.

Increasing $U$ reduces the magnitude of the
dominant antiferromagnetic exchange interactions
(Supplementary Table~S1), leading to a softening
of the magnon spectrum (Supplementary Fig.~S2).
At a fixed temperature, the reduction in magnon
energies enhances the thermal weighting factor
$\partial n_{\rm B}/\partial T$.
The acoustic branches account for approximately
$95\%$ of the resulting positive thermal-weighting
contribution, which more than compensates for
the reduction in the velocity contribution.
Consequently, increasing $U$ from $2.5$ to
$4.5$~eV enhances the spin-current coefficient
by approximately $48\%$, despite the simultaneous
reduction in the exchange contrast and peak
magnon splitting.
These results highlight the role of electronic
correlations in shaping thermal magnon spin
transport through their influence on the
magnetic exchange interactions and the thermal
accessibility of magnon excitations.

\section*{Supplementary Note 7: Polarization of the longitudinal magnon flux}

\begin{figure}[htbp]
 \centering
 \includegraphics[width=.95\textwidth]{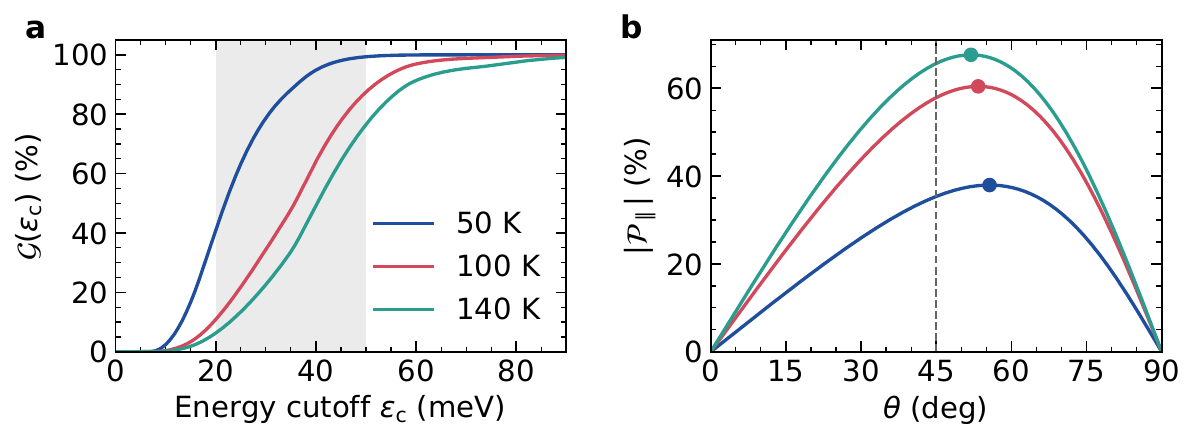}
 \caption{\textbf{Energy dependence and longitudinal flux polarization.}
 \textbf{a},~Cumulative signed fraction of $\sigma_{xy}$ from modes
 below a given excitation energy. The shaded interval from $20$ to
 $50$~meV accounts for $76.6\%$ of the response at $100$~K.
 \textbf{b},~Magnitude of the longitudinal flux polarization versus
 the angle $\theta$ of $-\nabla T$ from $a$. Dots mark its maxima. The dashed line
 marks the angle of maximum longitudinal spin-current magnitude.}
 \label{fig:ccso-polarization}
\end{figure}

\textbf{Energy-resolved spin transport.}
Figure~\ref{fig:ccso-polarization}a resolves
the net spin-current response by individual
magnon excitation energy.
We define the cumulative energy-resolved
fraction as

\begin{equation}
\mathcal G(\varepsilon_{\rm c})=
\frac{\sum_{\nu,\mathbf k}w_{xy,\nu}(\mathbf k)\,
\Theta(\varepsilon_{\rm c}-\varepsilon_{\nu\mathbf k})}
{\sum_{\nu,\mathbf k}w_{xy,\nu}(\mathbf k)},
\end{equation}
where $w_{xy,\nu}(\mathbf k)$ is the contribution of
mode $\nu$ to $W_{xy}(\mathbf k)$ in Eq.~(6) of the main text,
\begin{equation}
W_{xy}(\mathbf k)=\sum_\nu w_{xy,\nu}(\mathbf k),
\qquad
w_{xy,\nu}(\mathbf k)=s_{\nu\mathbf k}\,v_{\nu x}v_{\nu y}\,
\frac{\partial n_{\rm B}(\varepsilon_{\nu\mathbf k})}{\partial T},
\end{equation}
and $\varepsilon_{\rm c}$ is the cutoff on the magnon excitation energy.
At $100$~K, magnons with excitation energies
between $20$ and $50$~meV account for
$76.6\%$ of the net spin-current response.

\textbf{Longitudinal spin polarization.}
Let $A=\sigma_{xx}^{+}$, $B=\sigma_{yy}^{+}$
and $C=\sigma_{xy}$, where the superscript
$+$ denotes the contribution of magnons
carrying spin angular momentum $+\hbar$
along the $z$ axis.
The spin-resolved magnon number currents
$\mathbf j_s^N=-\mathbf L_s\nabla T$ satisfy
\begin{equation}
 \hbar\mathbf L_s=\begin{pmatrix}A&sC/2\\sC/2&B\end{pmatrix},
 \qquad
 \mathbf j^z=\hbar(\mathbf j_+^N-\mathbf j_-^N).
\end{equation}
For $-\nabla T$ at angle $\theta$ to $a$, the spin angular momentum
per magnon transported along $-\nabla T$, in units of $\hbar$, is
\begin{equation}
 \mathcal P_\parallel(\theta)=
 \frac{j^N_{+,\parallel}-j^N_{-,\parallel}}
 {j^N_{+,\parallel}+j^N_{-,\parallel}}
 =\frac{C\sin2\theta}{2(A\cos^2\theta+B\sin^2\theta)}.
\end{equation}
A common multiplicative relaxation time cancels in this ratio.
In the first quadrant, the largest magnitude occurs at
$\tan\theta_*=\sqrt{A/B}$ and equals $|C|/(2\sqrt{AB})$.
At $100$~K, the calculation described in Methods
gives $A=1.997$, $B=1.104$ and $|C|=1.794$~meV/K per layer.
The longitudinal spin current has its maximum magnitude at
$45^\circ$, where $|\mathcal P_\parallel|=57.9\%$. 
The magnitude of the longitudinal spin
polarization reaches $60.4\%$ near
$53.4^\circ$
(Fig.~\ref{fig:ccso-polarization}b)
because the longitudinal magnon number
flux depends on the gradient direction.
Branch-dependent
relaxation times can modify these values.

\end{document}